\documentclass[journal,10pt]{IEEEtran}
\usepackage[T1]{fontenc}
\usepackage[english]{babel}

\usepackage{amsmath,amssymb,amsfonts}
\usepackage{amsthm}
\usepackage{bm}
\usepackage{bbm}
\usepackage{dsfont}
\usepackage{array}
\usepackage{tabularx}
\usepackage{multirow}
\usepackage{makecell}
\usepackage{diagbox}
\usepackage{booktabs}
\usepackage{colortbl}
\usepackage{algorithm}
\usepackage{algorithmic}
\usepackage[caption=false]{subfig}
\usepackage{textcomp}
\usepackage{stfloats}
\usepackage{graphicx}
\usepackage{epstopdf}
\usepackage{url}
\usepackage[hidelinks]{hyperref}
\usepackage{cleveref}
\usepackage{verbatim}
\usepackage{cite}
\usepackage{float}
\usepackage{eqparbox}
\usepackage{indentfirst}
\usepackage{tablefootnote}
\usepackage{flushend}
\usepackage{afterpage}
\usepackage{xcolor}

\graphicspath{{./img/}}


\def\BibTeX{{\rm B\kern-.05em{\sc i\kern-.025em b}\kern-.08em
    T\kern-.1667em\lower.7ex\hbox{E}\kern-.125emX}}

\begin{document}
\bstctlcite{IEEEtranBSTCTL:nodash}

\title{
Physics-Inspired Proactive Channel Sampling for Data Down Scaling in Wireless AI Model Training}
\author{Ridong~Li,~\IEEEmembership{Graduate~Student~Member,~IEEE,}
Zhaoyang~Zhang,~\IEEEmembership{Fellow,~IEEE,}
Zirui~Chen,~\IEEEmembership{Member,~IEEE,}
            Zhaohui~Yang,~\IEEEmembership{Member,~IEEE,}
            and Richeng~Jin,~\IEEEmembership{Member,~IEEE } 

\thanks{This work has been submitted to the IEEE for possible publication. Copyright may be transferred without notice, after which this version may no longer be accessible.}
\thanks{Part of this work was presented at the 2025 IEEE 36th International Symposium on Personal, Indoor and Mobile Radio Communications (PIMRC)~\cite{li2025scenarioDiversity} and received the Best Paper Award.}
\thanks{This work was supported in part by the National Natural Science Foundation of China under Grants 62394292, 62631025 and 624B2129, and in part by the Fundamental Research Funds for the Central Universities under Grant 226-2024-00069. (\textit{Corresponding Author: Zhaoyang Zhang})}
\thanks{Ridong Li, Zhaoyang Zhang, Zirui Chen, Zhaohui Yang, and Richeng Jin are with College of Information Science and Electronic Engineering, Zhejiang University, Hangzhou 310027, China, and also with Zhejiang Provincial Key Laboratory of Multi-modal Communication Networks and Intelligent Information Processing, Hangzhou 310027, China. (E-mails: \{lrd, ning\_ming, ziruichen, yang\_zhaohui, richengjin\}@zju.edu.cn).}}%

\maketitle

\begin{abstract}
In learning-based wireless communication tasks like predictive or generative channel acquisition, the effective training of AI models usually calls for scaling up in training data due to the complex heavy-tailed distribution of channel data in practical scenarios, especially when generalization across different scenarios is required. This brings unaffordable costs of both data collection and model training. In this paper, we propose a physics-inspired measurement-free proactive sampling framework for channel data collection for wireless AI model training, motivated by the fact that, local similarity among physical scenarios usually means certain similarity in channel characteristics and thus collecting data from some diverse and representative locations may help to scale down the training dataset. Specifically, we utilize publicly available coarse environmental maps to extract the geometric features, with which we further explore a set of location-dependent multipath propagation features under given system configurations. Based on these features, a physically interpretable multipath-feature similarity metric is constructed to characterize the channel structural resemblance across locations. Then a representative sampling problem is formulated as a cardinality-constrained tail-aware similarity-coverage problem, and a stochastic greedy selection heuristic is used to exploit the locality of channel similarity. Experiments over 16 urban scenarios and three mainstream neural network architectures with different training-data budgets demonstrate that, our proposed approach significantly improves both the sampling efficiency and the multi-scenario generalization in comparison with conventional sampling strategies. In particular, it reduces the 95th-percentile NMSE by more than 10 dB at moderate sampling budgets, without any pre-collected measurement to supervise the sampling. 


\end{abstract}


\section{Introduction}

\begin{figure*}[!t]
\centering
\includegraphics[width=\textwidth]{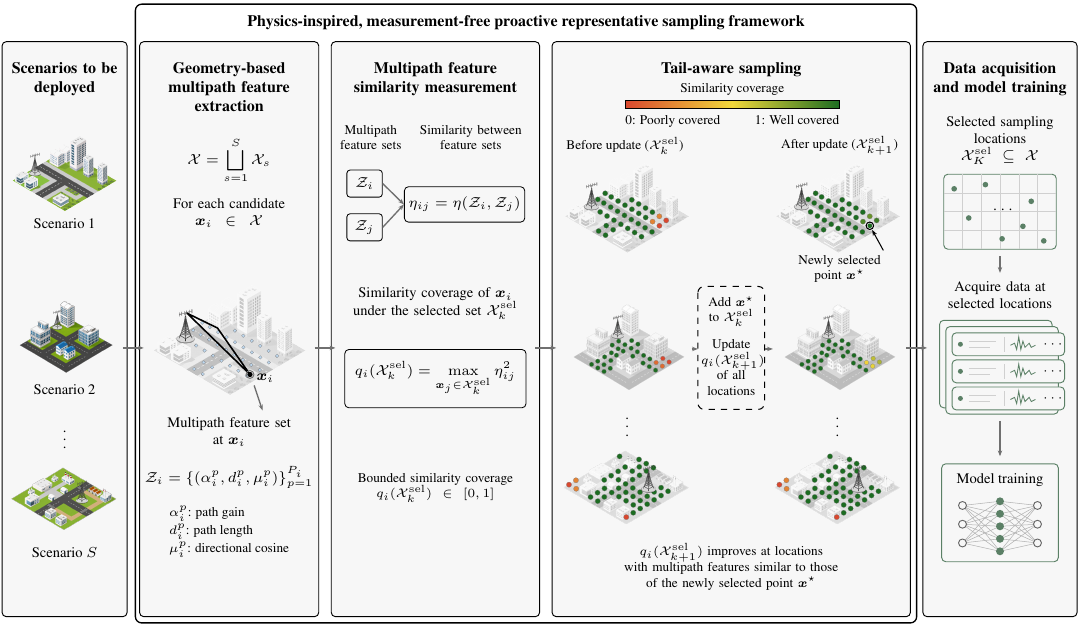}
\caption{Overview of the proposed physics-inspired, measurement-free proactive representative sampling framework for wireless AI. Map-derived multipath features and their similarities guide tail-aware location selection for subsequent data acquisition and model training.}
\label{fig_workflow}
\end{figure*}

The integration of deep learning (DL) into wireless communications has achieved remarkable success in tasks such as channel estimation and reconstruction, channel decoding, beamforming, resource allocation, modulation recognition, and localization \cite{mao2018deep,wireless_physical_layer,qin2019deep,peng2021survey}. In beyond-5G and 6G networks, it is widely envisioned that AI-driven techniques will enable intelligent, adaptive network operations across a broad range of scenarios\cite{letaief2019roadmap}. However, a fundamental challenge is that data-driven wireless models often fail to generalize when deployed in environments different from those seen in training. Empirical studies and surveys have shown that even state-of-the-art DL models, which can outperform classical methods under a fixed scenario, may suffer drastic performance degradation under distribution shifts\cite{akrout2023domain, hendrycks2019benchmarking}.

This limitation becomes particularly critical under the 6G vision of ubiquitous intelligence, where wireless AI models are expected to operate reliably across heterogeneous scenarios rather than within a single well-curated environment. Extending strong single-scenario performance to reliable multi-scenario generalization is therefore a prerequisite for scalable wireless intelligence. In this context, continuously scaling up wireless models toward reliable multi-scenario generalization has emerged as a prominent research direction \cite{BAIM,Telecom,LLM_6G}. However, it usually calls for scaling up in training data and brings unaffordable costs of both data collection and model training.

Given the challenges above, it becomes clear that a key question remains open: How can we proactively identify the most informative locations across scenarios for training-data collection, so that the wireless AI model can achieve broad generalization with limited data? In other words, rather than passively collecting massive data, we seek a proactive representative sampling strategy to maximize generalization per unit data. The intuition is that geographically distinct scenarios may still induce similar local multipath propagation characteristics when they share comparable environmental geometry. Consequently, many locations across scenarios can be redundant from the perspective of training wireless AI models. For example, two urban micro-cell scenarios with similar building densities and street widths are likely to produce similar multipath channel statistics, even if they are geographically distinct. This suggests that identifying and reducing redundant sampling over such structurally similar locations can effectively lower both training-data collection and model-training costs.

In the machine learning literature, active learning (AL) and data subset selection address related problems by querying or retaining samples expected to provide the greatest learning benefit \cite{settles2009active,ren2021deepactive}.  Core-set methods construct a compact subset that approximately covers the support of the data distribution \cite{sener2018coreset}, whereas batch acquisition methods jointly account for sample informativeness and redundancy through mutual-information or gradient-embedding criteria \cite{kirsch2019batchbald,ash2020badge}. These studies establish that exhaustive data acquisition can often be replaced by informative subset selection.

In wireless communications, active learning has been explored for measurement-efficient data acquisition and model training \cite{soltani2024learningfrombest,polyzos2024bayesian,shrestha2023spectrum,chen2025active3d}. Specifically, in \cite{soltani2024learningfrombest}, active learning is used for multimodal mmWave beam selection to support sample-efficient model training. The work in \cite{polyzos2024bayesian} applies Bayesian active learning to radio-map reconstruction by selecting informative 5G measurement locations according to predictive uncertainty. The studies in \cite{shrestha2023spectrum,chen2025active3d} optimize autonomous UAV routes or three-dimensional measurement trajectories toward insufficiently observed regions. There have also been recent efforts to quantify dataset similarity in wireless communications \cite{ chi_square,Similarity_and_Diversity,UMAP,morais2026wireless}. Specifically, in \cite{chi_square}, a chi-square test applied to expert-defined features is used to assess the similarity of RF datasets. The work in \cite{Similarity_and_Diversity} extracts features such as power delay profiles (PDP) from channel state information (CSI), and then computes sample-wise distances to quantify dataset similarity. The authors in \cite{UMAP} employ uniform manifold approximation and projection (UMAP) for dimensionality reduction and leverage the Wasserstein distance to evaluate distributional differences among wireless datasets. By measuring the distributional distance between two wireless datasets, one can predict how well a model trained on one dataset will transfer to another\cite{morais2026wireless}. The work in \cite{morais2026wireless} achieved a Pearson correlation above 0.85 between a proposed dataset distance and the cross-dataset performance of models.

Despite the encouraging advancements in informative data subset selection and wireless dataset-similarity assessment, existing approaches invariably rely on pre-collected measurements from each scenario. However, collecting data in advance from each scenario is prohibitively expensive, limiting their applicability in practical systems. Moreover, for many operational scenarios, especially new or prospective deployments, few or no measurements may be available a priori, making data-driven selection infeasible at the sampling-design stage.

This limitation suggests that the information source for sampling must be shifted from measured channel samples to prior knowledge available before measurement. In wireless propagation, such prior knowledge can naturally be obtained from the physical environment: for a given BS location and configuration, the dominant path structure, blockage conditions, delays, and angular characteristics are largely governed by the relative geometry among the BS, user locations, and surrounding scatterers. Therefore, locations from different scenarios may exhibit similar multipath propagation characteristics when they share comparable environmental geometry, even before their CSI is measured. This observation motivates a measurement-free route for proactive representative sampling, where cross-location similarity is inferred from map-derived propagation features rather than from pre-collected channel datasets. This perspective is supported by several recent developments in map-assisted wireless modeling. Channel knowledge maps (CKMs) exploit location-tagged channel knowledge and environmental side information to support site-specific channel inference and reduce real-time CSI acquisition overhead \cite{zeng2021ckm,zeng2024ckmtutorial}. Map-based propagation-learning approaches, such as RadioUNet, further demonstrate that building geometry can provide useful prior information for predicting location-dependent propagation quantities \cite{levie2021radiounet}. Meanwhile, publicly available geographic databases, particularly OpenStreetMap (OSM), offer scalable access to coarse building footprints, road layouts, and other environmental geometry \cite{haklay2008osm}. These developments establish that environmental maps contain propagation-relevant prior information.

Motivated by this gap and by the availability of map-derived propagation priors, we propose a novel physics-inspired proactive representative sampling framework to achieve efficient wireless AI generalization across multiple scenarios without requiring any prior measurements. The key insight is that effective representative-data selection for wireless AI generalization does not necessarily require pre-collected channel datasets, but can instead be performed by identifying representative locations from a physically meaningful multipath propagation-feature space across multiple scenarios. By combining coarse environmental geometry with electromagnetic propagation principles, we can proactively infer the underlying multipath propagation characteristics at candidate locations in each scenario and quantify the similarities among these location-wise propagation features. This makes it possible to identify representative locations before measurement, thereby guiding representative data collection for multi-scenario generalization. Notably, geometric features can be extracted using only publicly available GPS maps, thereby reducing the dependence on pre-collected channel measurements for sampling design.
The main contributions of this paper are summarized as follows: 
\begin{itemize}
    \item We propose a physics-inspired, measurement-free proactive representative sampling framework that selects informative training locations for efficient wireless AI generalization using only publicly available coarse environmental maps, circumventing the prohibitive cost of pre-collected measurements across multiple scenarios.
\item We design a physically interpretable multipath-feature similarity metric to quantify the similarity of multipath features across different locations and scenarios. This metric effectively captures the intrinsic similarities related to model transferability.
    \item We formulate representative location selection as a tail-aware similarity-coverage problem that prioritizes the lowest-covered candidate locations and use a stochastic greedy selection heuristic. 
    \item Through extensive experiments over sixteen heterogeneous urban scenarios, we demonstrate that the proposed approach consistently improves sampling efficiency and multi-scenario generalization under limited training-data budgets.

\end{itemize}

The remainder of this paper is organized as follows. Section II introduces the system model and formulates the multi-scenario learning and generalization problem. Section III presents the proposed measurement-free similarity assessment and representative sampling framework. Section IV evaluates the sampling efficiency and multi-scenario generalization performance of the proposed approach. Finally, Section V concludes the paper.

\section{System Model and Problem Formulation}\label{sec::system_model}

\subsection{Channel Model}\label{subsec::scenerio}
We consider massive multiple-input multiple-output (MIMO) uplink communication systems, each involving a base station (BS) equipped with a $N_{\mathrm r}$-element uniform linear array (ULA) antenna with half-wavelength element spacing, serving multiple single-antenna users. The systems employ orthogonal frequency division multiplexing (OFDM) modulation with $N_{\mathrm c}$ subcarriers. In each scenario, the uplink channel from a user at location $\boldsymbol{x}_i$ to the BS is assumed to be composed of $P(\boldsymbol{x}_i)$ multipath components, and the frequency-domain channel matrix can be expressed as:
\begin{equation}
\resizebox{0.90\columnwidth}{!}{$\displaystyle
\mathbf{H}\!\left(\mathcal{Z}(\boldsymbol{x}_i)\right)
=\sum_{p=1}^{P(\boldsymbol{x}_i)}\alpha_p(\boldsymbol{x}_i)
e^{-j\frac{2\pi}{\lambda_c}d_p(\boldsymbol{x}_i)}
\mathbf{a}_{\mathrm f}\!\left(d_p(\boldsymbol{x}_i)\right)
\mathbf{a}_{\mathrm r}^{\mathsf T}\!\left(\mu_p(\boldsymbol{x}_i)\right),
$}
\label{eq:channel_model}
\end{equation}
where $\mathbf{a}_{\mathrm f}(d)\in\mathbb{C}^{N_{\mathrm c}\times 1}$ and $\mathbf{a}_{\mathrm r}(\mu)\in\mathbb{C}^{N_{\mathrm r}\times 1}$ denote the frequency-domain and spatial steering vectors for a path length $d$ and a directional cosine $\mu$, respectively, given by
\begin{equation}
\mathbf{a}_{\mathrm f}(d)
=
\left[
1,\,
e^{-j\frac{2\pi}{c}\Delta f\, d},\,
\ldots,\,
e^{-j\frac{2\pi}{c}(N_{\mathrm c}-1)\Delta f\, d}
\right]^{\mathsf T},
\label{eq:freq_steering}
\end{equation}
and
\begin{equation}
\mathbf{a}_{\mathrm r}(\mu)
=
\left[
1,\,
e^{-j\pi \mu},\,
\ldots,\,
e^{-j\pi (N_{\mathrm r}-1)\mu}
\right]^{\mathsf T},
\label{eq:spatial_steering}
\end{equation}
where $\Delta f$ denotes the subcarrier spacing and $c$ is the speed of light. In \eqref{eq:channel_model}, $\lambda_c=c/f_c$ denotes the carrier wavelength at carrier frequency $f_c$. For the $p$-th path at location $\boldsymbol{x}_i$, $\alpha_p(\boldsymbol{x}_i)$, $d_p(\boldsymbol{x}_i)$, and $\mu_p(\boldsymbol{x}_i)$ denote the path gain, the physical propagation distance, and the spatial directional cosine of the incident plane-wave direction relative to the array axis, respectively. In particular, $\mu_p(\boldsymbol{x}_i) \triangleq \boldsymbol{k}_p^{\mathsf T}(\boldsymbol{x}_i)\boldsymbol{r}$, where $\boldsymbol{k}_p(\boldsymbol{x}_i)$ is the unit vector along the propagation direction and $\boldsymbol{r}$ is the unit vector along the axial direction of the antenna array. The collection of these multipath propagation features at location $\boldsymbol{x}_i$ is denoted by $\mathcal{Z}(\boldsymbol{x}_i)\triangleq\{(\alpha_p(\boldsymbol{x}_i),d_p(\boldsymbol{x}_i),\mu_p(\boldsymbol{x}_i))\}_{p=1}^{P(\boldsymbol{x}_i)}$. For notational brevity, we write $\mathcal{Z}_i\triangleq\mathcal{Z}(\boldsymbol{x}_i)$, $P_i\triangleq P(\boldsymbol{x}_i)$, $\alpha_i^p\triangleq\alpha_p(\boldsymbol{x}_i)$, $d_i^p\triangleq d_p(\boldsymbol{x}_i)$, and $\mu_i^p\triangleq\mu_p(\boldsymbol{x}_i)$ in the sequel.

Under the adopted parametric channel model, the channel realization at a candidate user location $\boldsymbol{x}_i$ is denoted by $\mathbf{H}_i\triangleq\mathbf{H}(\mathcal{Z}_i)$ and is determined by the corresponding multipath propagation-feature set $\mathcal{Z}_i$ through \eqref{eq:channel_model}.

\subsection{Error-Tail Sampling Problem}

For reliable multi-scenario wireless-AI deployment, the sampling objective should be formulated from the perspective of high-error suppression over deployment locations. Favorable average performance does not by itself guarantee deployment reliability, since a small fraction of large location-wise prediction errors can still induce localized failures. We therefore focus on the upper tail of the location-wise error profile and seek an acquisition set that reduces the least reliable fraction of candidate locations.

For multi-scenario deployment, let $S$ denote the number of scenarios and $\mathcal{X}_s$ the discretized candidate-location set in scenario $s$, and define the global candidate-location set as
\begin{equation}
\mathcal{X}
=
\bigsqcup_{s=1}^{S}\mathcal{X}_s,
\qquad
N\triangleq|\mathcal{X}|,
\end{equation}
where $\bigsqcup$ emphasizes that locations from different scenarios are treated as distinct candidates.
For compact notation, let $\mathcal{I}\triangleq\{1,\ldots,N\}$ index the locations in $\mathcal{X}$, with $\boldsymbol{x}_i$ denoting the $i$-th candidate location.

Consider a wireless AI model $f_{\theta}$ with input $\mathbf{H}_{\Omega,i}$, the entries of $\mathbf{H}_i$ indexed by the observed antenna--subcarrier set $\Omega$. Let $T(\mathbf{H}_i)$ denote the target quantity derived from $\mathbf{H}_i$, such as the reconstructed CSI, a beamforming decision, or another task-specific output. Given a training-sample budget $K$, the set of selected sampling locations is denoted by
\begin{equation}
\mathcal{X}^{\mathrm{sel}}_K\subseteq\mathcal{X},
\qquad
|\mathcal{X}^{\mathrm{sel}}_K|=K.
\end{equation}
After collecting channel samples at the locations in $\mathcal{X}^{\mathrm{sel}}_K$, the model parameter is obtained by empirical risk minimization,
\begin{equation}
\widehat{\theta}(\mathcal{X}^{\mathrm{sel}}_K)
=
\operatorname*{arg\,min}_{\theta}
\frac{1}{K}
\sum_{\boldsymbol{x}_i\in\mathcal{X}^{\mathrm{sel}}_K}
\ell\!\left(
f_{\theta}\!\left(\mathbf{H}_{\Omega,i}\right),
T\!\left(\mathbf{H}_i\right)
\right),
\label{eq:sample_dependent_training}
\end{equation}
where $\ell(\cdot)$ is the associated loss. The resulting prediction error at the location $\boldsymbol{x}_i\in\mathcal{X}$ is
\begin{equation}
L_{\boldsymbol{x}_i}(\mathcal{X}^{\mathrm{sel}}_K)
\triangleq
\ell\!\left(
f_{\widehat{\theta}(\mathcal{X}^{\mathrm{sel}}_K)}
\!\left(\mathbf{H}_{\Omega,i}\right),
T\!\left(\mathbf{H}_i\right)
\right).
\label{eq:location_error}
\end{equation}
For an upper-tail fraction $\beta\in(0,1)$, define $m_\beta=\lceil\beta N\rceil$. The requirement of reliable generalization leads to the following tail-error minimization problem:
\begin{equation}
\begin{aligned}
\min_{\mathcal{X}^{\mathrm{sel}}_K\subseteq\mathcal{X}} \quad
&\frac{1}{m_\beta}
\max_{\substack{\mathcal{T}\subseteq\mathcal{I}\\|\mathcal{T}|=m_\beta}}
\sum_{i\in\mathcal{T}} L_{\boldsymbol{x}_i}(\mathcal{X}^{\mathrm{sel}}_K)\\
\text{s.t.}\quad
&|\mathcal{X}^{\mathrm{sel}}_K|=K.
\end{aligned}
\label{eq:error_tail_sampling_problem}
\end{equation}
This objective minimizes the average prediction error over the upper tail and therefore promotes reliable generalization by suppressing the worst localized generalization failures. Directly solving \eqref{eq:error_tail_sampling_problem} is infeasible at the sampling-design stage, because the realized upper-tail generalization error can be evaluated only after channel samples have been collected for a chosen acquisition set, the wireless-AI model has been trained, and the trained model has been tested over the candidate-location set.

Nevertheless, \eqref{eq:channel_model} indicates that the channel response at each candidate location $\boldsymbol{x}_i$ is characterized by its location-wise multipath propagation-feature set $\mathcal{Z}_i$. This feature-to-response relation makes it possible to derive, in reverse, a similarity measure expressed in terms of the underlying multipath propagation features, thereby characterizing the propagation-response similarity between candidate locations. Since these propagation features can be inferred from publicly available environmental maps together with BS deployment information, the resulting similarity coverage can be evaluated before channel acquisition and model training. Based on this induced similarity, we can use the lower tail of the similarity-coverage profile as the representative-sampling target, prioritizing the improvement of coverage levels for the least-covered candidate locations and thereby mitigating the risk associated with the high-error tail of generalization.

\section{Measurement-Free Representative Sampling}

Building on the above surrogate principle, this section develops a physics-inspired, measurement-free proactive representative sampling framework. As illustrated in Fig.~\ref{fig_workflow}, the framework uses coarse environmental maps and BS deployment information to select sampling locations across the scenarios to be deployed, before channel acquisition and model training. It comprises geometry-based multipath feature extraction, multipath-feature similarity measurement, and tail-aware sampling, without requiring pre-collected channel measurements for sampling design.

For each candidate location $\boldsymbol{x}_i\in\mathcal{X}$, we combine the scenario map, BS location and antenna orientation, and coarse material information with physics-based propagation modeling to obtain the multipath feature set $\mathcal{Z}_i=\{(\alpha_i^p,d_i^p,\mu_i^p)\}_{p=1}^{P_i}$. Here, $\alpha_i^p$, $d_i^p$, and $\mu_i^p$ denote the path gain, path length, and directional cosine with respect to the array axis of the $p$-th valid path, respectively, and $P_i$ is the number of valid paths. The geometry-based procedure illustrated in Fig.~\ref{fig_procedure} combines visibility analysis and mirror-BS construction with simplified propagation laws for LoS and reflected paths.

Using the feature-to-response relation of the MIMO-OFDM model, we derive the multipath-feature similarity $\eta_{ij}=\eta(\mathcal{Z}_i,\mathcal{Z}_j)$ and evaluate each candidate location's similarity coverage under the current selected set $\mathcal{X}^{\mathrm{sel}}_k$. Tail-aware sampling then iteratively selects locations to improve the low-coverage tail. Adding a new location $\boldsymbol{x}^{\star}$ improves coverage where its multipath features provide a closer match than those already represented in the selected set; such locations may lie in the same scenario or in other scenarios. After $K$ selections, the resulting sampling-location set $\mathcal{X}^{\mathrm{sel}}_K\subseteq\mathcal{X}$ specifies where channel data are acquired for subsequent wireless-AI model training. This separates measurement-free sampling design from data acquisition and training, with the aim of reducing the measurements needed for reliable multi-scenario generalization.

\subsection{Geometry-Based Multipath Feature Extraction}
\begin{figure}[!t]
\centering
\includegraphics[width=0.92\linewidth]{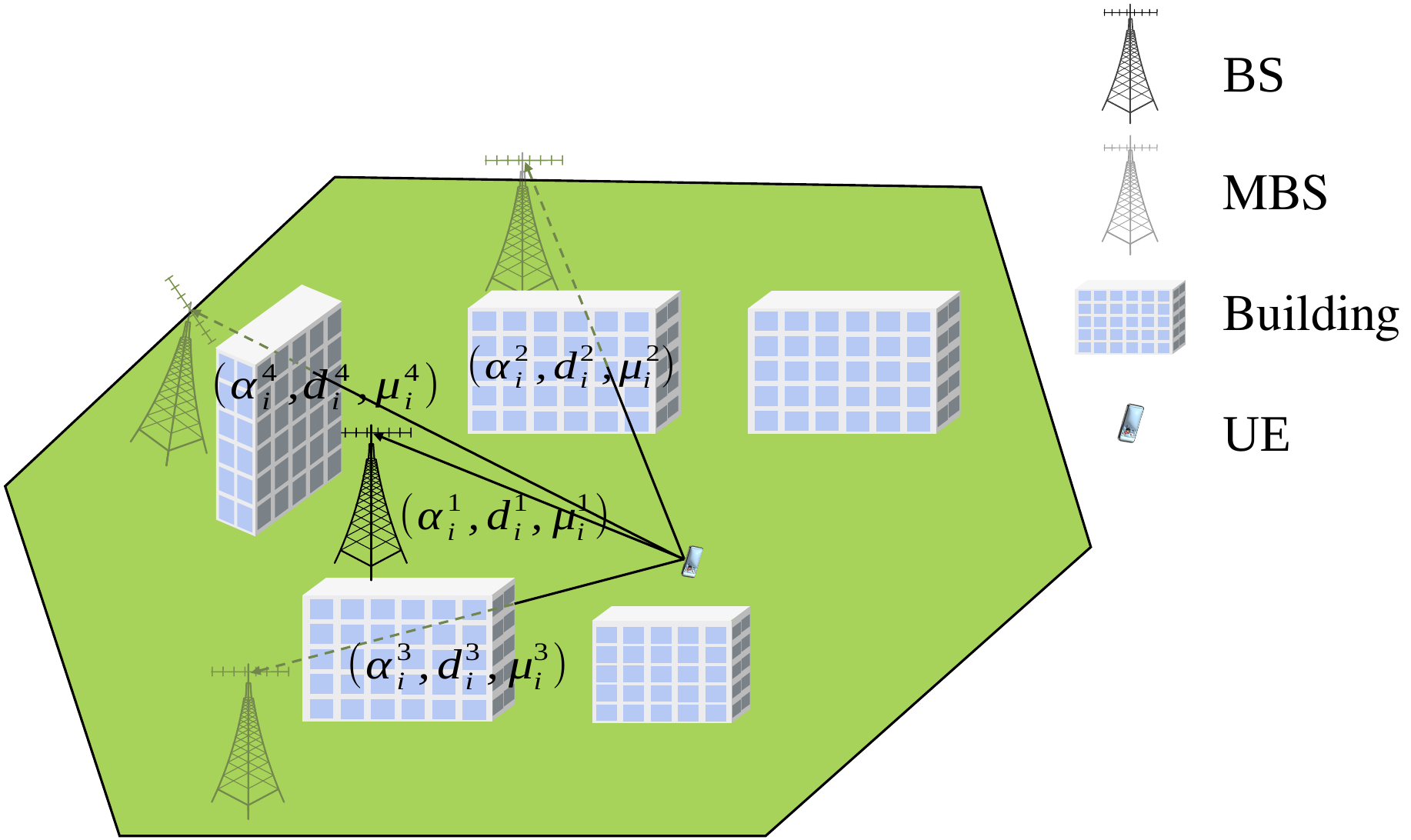}
\caption{Illustration of the geometry-based procedure for extracting location-wise multipath propagation features from coarse environmental maps.}
\label{fig_procedure}
\end{figure}

By considering the positions of the base station and its mirror base stations (MBSs), along with the building occlusion conditions provided in the coarse environmental map, the location-wise wireless propagation features can be determined. Specifically, as shown in Fig.~\ref{fig_procedure}, we first determine the locations of the MBSs by reflecting the BS across the reflecting plane. Next, we filter the valid paths for each location under building occlusions and compute the path length $d$ along with the corresponding directional cosine $\mu$. Meanwhile, for each valid path, we associate a coarse path gain $\alpha$ using a Friis-based path-loss model with an effective reflection coefficient $\Gamma(\theta)$ whenever a specular reflection is involved.  Finally, for each location point indexed by $i$, we compile the resulting electromagnetic propagation features $\mathcal{Z}_i=\left\{\bigl(\alpha_{i}^{p},d_{i}^{p},\mu_{i}^{p}\bigr)\right\}_{p=1}^{P_i}$, where $P_i$ is the number of valid multipath components at location $i$.

Let $\boldsymbol{x}_{\mathrm{b}}\in\mathbb{R}^3$ denote the BS location and $\boldsymbol{x}_{i}\in\mathbb{R}^3$ denote the $i$-th UE location. For each building boundary segment $L$ in the $x$-$y$ plane in the coarse map, let $\boldsymbol{c}_L\in\mathbb R^2$ be its midpoint and $\boldsymbol{n}_L\in\mathbb R^2$ be its outward unit normal. We embed them into $\mathbb R^3$ by $\tilde{\boldsymbol{c}}_L=[\boldsymbol{c}_L^{\mathsf T},0]^{\mathsf T}$ and $\tilde{\boldsymbol{n}}_L=[\boldsymbol{n}_L^{\mathsf{T}},0]^{\mathsf T}$. An MBS is introduced only when the BS lies on the exterior side of the boundary plane, i.e., $\tilde{\boldsymbol{n}}_L^{\mathsf{T}}(\boldsymbol{x}_{\mathrm{b}}-\tilde{\boldsymbol{c}}_L)>0$. In this case, the corresponding MBS location is obtained by reflecting $\boldsymbol{x}_{\mathrm{b}}$ across the vertical plane supported by $L$,
\begin{equation}
\label{eq:mbs_compact}
\boldsymbol{x}_{\mathrm{m}}(L) = \boldsymbol{x}_{\mathrm{b}} - 2\,\tilde{\boldsymbol{n}}_L\tilde{\boldsymbol{n}}_L^{\mathsf{T}}(\boldsymbol{x}_{\mathrm{b}}-\tilde{\boldsymbol{c}}_L).
\end{equation}
We then perform a visibility-based filtering using the coarse map: a LoS path is valid if the segment $\overline{\boldsymbol{x}_{\mathrm{b}}\boldsymbol{x}_{i}}$ does not intersect any building polygon. A reflected path associated with $L$ is valid if the ray $\overline{\boldsymbol{x}_{\mathrm{m}}(L)\boldsymbol{x}_{i}}$ intersects $L$ at a reflection point $\boldsymbol{x}_{i,\mathrm{ref}}^p$ and both segments $\overline{\boldsymbol{x}_{\mathrm{b}}\boldsymbol{x}_{i,\mathrm{ref}}^p}$ and $\overline{\boldsymbol{x}_{i,\mathrm{ref}}^p\boldsymbol{x}_{i}}$ are not blocked by other buildings.

For each component $p$, we define its geometric source point by $\boldsymbol{s}_i^p$, where $\boldsymbol{s}_i^p=\boldsymbol{x}_{\mathrm{b}}$ for the LoS component and $\boldsymbol{s}_i^p=\boldsymbol{x}_{\mathrm{m}}(L_i^p)$ for the reflection component induced by $L_i^p$. The corresponding path length and global unit direction are given by
\begin{equation}
\label{eq:dv_compact}
d_i^p=\|\boldsymbol{x}_{i}-\boldsymbol{s}_i^p\|_2,\qquad
\boldsymbol{k}_i^{p}=\frac{\boldsymbol{x}_{i}-\boldsymbol{s}_i^p}{\|\boldsymbol{x}_{i}-\boldsymbol{s}_i^p\|_2}.
\end{equation}
For consistent comparisons of multipath directions across different scenarios and BS configurations, we convert the global direction vector $\boldsymbol{k}_i^{p}$ into the corresponding local antenna coordinate system, where the unit direction vector $\boldsymbol{k}_{i,\mathrm{loc}}^p$ is given by
\begin{equation}
\label{eq:p_compact}
\boldsymbol{k}_{i,\mathrm{loc}}^{p}
= \mathbf{M}_i^{p}\,\mathbf{R}(\varphi,\vartheta,\psi)^{\mathsf T}\,\boldsymbol{k}_i^{p},
\end{equation}
where $\mathbf{R}(\varphi,\vartheta,\psi)$ and the mirror operator $\mathbf{M}_i^p$ follows the 3GPP coordinate conventions \cite{3GPP}. If the path connects directly to the BS without any reflection, $\mathbf{M}_i^p$ reduces to the identity matrix. Then we obtain
\begin{equation}
\label{eq:u_compact}
\mu_i^p = (\boldsymbol{k}_{i,\mathrm{loc}}^{p})^{\mathsf T}\boldsymbol{r}_{\mathrm{loc}}
= \bigl(\mathbf{M}_i^p\,\mathbf{R}(\varphi,\vartheta,\psi)^{\mathsf T}\boldsymbol{k}_i^p\bigr)^{\mathsf T}\boldsymbol{r}_{\mathrm{loc}},
\end{equation}
where \(\boldsymbol{r}_{\mathrm{loc}}\) denotes the unit vector along the axial direction of the antenna array in the local antenna coordinate system. For a ULA whose array axis is aligned with the $x$-axis in the local antenna coordinate system, \(\boldsymbol{r}_{\mathrm{loc}}=[1,0,0]^{\mathsf T}\).

Having determined the path geometry $\{d_i^p,\mu_i^p\}$, we then associate each valid propagation component with a coarse path-gain coefficient $\alpha_i^p$ to approximate its contribution to the received field strength. We adopt a Friis-type decay with an incidence-angle-dependent reflection coefficient:
\begin{equation}
\label{eq:alpha_compact}
\alpha_i^p \triangleq C\,\frac{\lambda_c}{4\pi d_i^p}\, g_i^p,
\qquad
g_i^p=
\begin{cases}
1, & \text{LoS},\\
\Gamma(\theta_i^p), & \text{specular reflection},
\end{cases}
\end{equation}
where $\lambda_c=c/f_c$ and $C$ absorbs scenario-independent constants (e.g., antenna gains), which will be eliminated after normalization.
\begin{equation}
\label{eq:theta_compact}
\cos\theta_i^p=\big|(\boldsymbol{k}_{\mathrm{in}, i}^{p})^{\mathsf{T}}\tilde{\boldsymbol{n}}_{L_i^p}\big|,\qquad
\boldsymbol{k}_{\mathrm{in},i}^{p}=\frac{\boldsymbol{x}_{i,\mathrm{ref}}^p-\boldsymbol{x}_{\mathrm{b}}}{\|\boldsymbol{x}_{i,\mathrm{ref}}^p-\boldsymbol{x}_{\mathrm{b}}\|_2}.
\end{equation}
where $\Gamma(\theta_i^p)$ is instantiated from the Fresnel reflection coefficients determined by the surface material. For a generic incidence angle $\theta$, we use the effective reflection coefficient
\begin{equation}
\begin{aligned}
|\Gamma_{\mathrm{eff}}(\theta)|^2
&=\frac{1}{2}\sum_{\xi\in\{\perp,\parallel\}}
\left|
\frac{a_\xi\cos\theta-\sqrt{\tilde{\varepsilon}_r-\sin^2\theta}}
{a_\xi\cos\theta+\sqrt{\tilde{\varepsilon}_r-\sin^2\theta}}
\right|^2,
\end{aligned}
\end{equation}
where $\xi\in\{\perp,\parallel\}$ indexes the perpendicular and parallel polarizations, $a_\perp=1$, $a_\parallel=\tilde{\varepsilon}_r$,
$\tilde{\varepsilon}_r=\varepsilon_r-j\frac{\sigma}{\omega\varepsilon_0}$,
$\varepsilon_r$ and $\sigma$ denote the material relative permittivity and conductivity, $\varepsilon_0$ is the vacuum permittivity, $j=\sqrt{-1}$, and $\omega=2\pi f_c$. Finally, we form the electromagnetic propagation feature set at each location $i$ as
$\mathcal{Z}_i=\mathcal{Z}(\boldsymbol{x}_i)=\left\{(\alpha_i^p,d_i^p,\mu_i^p)\right\}_{p=1}^{P_i}$, which will be used in the subsequent representative sampling. The single-path case is included in this path-set representation by setting $P_i=1$.

\subsection{Multipath-Feature Similarity Assessment}

With the location-wise multipath propagation features extracted for the candidate locations, the feature-to-response relation enables response-level similarity to be traced back to the underlying multipath features. This yields a response-induced multipath-feature similarity measure, which serves as the basis for evaluating similarity coverage in the subsequent representative-sampling approach.

For two locations $\boldsymbol{x}_i$ and $\boldsymbol{x}_j$ with nonzero channel responses $\mathbf{H}_i$ and $\mathbf{H}_j$, we compare their normalized response patterns, which remove the overall response-energy scale while retaining the spatial--frequency multipath response pattern, including the relative contributions of the constituent paths. The corresponding response-space distance is defined as
\begin{equation}
\begin{aligned}
d_{\mathrm{sys}}^{2}(\boldsymbol{x}_i,\boldsymbol{x}_j)
&\triangleq
\left\|
\frac{\operatorname{vec}(\mathbf{H}_i)}
{\left\|\mathbf{H}_i\right\|_{F}}
-
\frac{\operatorname{vec}(\mathbf{H}_j)}
{\left\|\mathbf{H}_j\right\|_{F}}
\right\|_{2}^{2}\\
&=
\left\|
\frac{\operatorname{vec}(\mathbf{H}_i)}
{\left\|\mathbf{H}_i\right\|_{F}}
\right\|_{2}^{2}
+
\left\|
\frac{\operatorname{vec}(\mathbf{H}_j)}
{\left\|\mathbf{H}_j\right\|_{F}}
\right\|_{2}^{2}\\
&\quad-
\eta_{\mathrm{sys}}(\boldsymbol{x}_i,\boldsymbol{x}_j)-\eta_{\mathrm{sys}}^{\ast}(\boldsymbol{x}_i,\boldsymbol{x}_j)\\
&=
2-2\Re\!\left\{\eta_{\mathrm{sys}}(\boldsymbol{x}_i,\boldsymbol{x}_j)\right\}.
\end{aligned}
\label{eq:response_space_distance}
\end{equation}
where $\eta_{\mathrm{sys}}(\boldsymbol{x}_i,\boldsymbol{x}_j)$ denotes the normalized response correlation,
\begin{equation}
\begin{aligned}
\eta_{\mathrm{sys}}(\boldsymbol{x}_i,\boldsymbol{x}_j)
&\triangleq
\frac{
\operatorname{vec}(\mathbf{H}_i)^{H}
\operatorname{vec}(\mathbf{H}_j)
}{
\left\|\mathbf{H}_i\right\|_{F}
\left\|\mathbf{H}_j\right\|_{F}
}.
\end{aligned}
\label{eq:eta_sys}
\end{equation}
Let $\mathbf{H}_i^p$ denote the $p$-th path component at location $\boldsymbol{x}_i$ in \eqref{eq:channel_model}, so that $\mathbf{H}_i=\sum_{p=1}^{P_i}\mathbf{H}_i^p$, and define $\mathbf{H}_j^p$ analogously. When the system bandwidth $B$ or the number of BS antennas $N_{\mathrm r}$ is sufficiently large, different path components become weakly correlated. We retain the dominant paths, associate them by descending path power, and zero-pad missing paths to obtain $P^\star$ pairs. Neglecting unpaired cross-location terms and within-location inter-path correlations gives
\begin{equation}
\begin{aligned}
\eta_{\mathrm{sys}}(\boldsymbol{x}_i,\boldsymbol{x}_j)
&\approx
\frac{\sum_{p=1}^{P^\star}\mathrm{vec}(\mathbf{H}_i^p)^{H}\mathrm{vec}(\mathbf{H}_j^p)}
{\left\|\mathbf{H}_i\right\|_{F}\left\|\mathbf{H}_j\right\|_{F}}\\
&\approx
\frac{\sum_{p=1}^{P^\star}(\alpha_i^p)^{\ast}\,\alpha_j^p\,\eta_p(\Delta d_p,\Delta \mu_p)}
{\sqrt{\sum_{p=1}^{P^\star}|\alpha_i^p|^2}\,
\sqrt{\sum_{p=1}^{P^\star}|\alpha_j^p|^2}},
\end{aligned}
\label{eq:eta_approx}
\end{equation}
where $\Delta d_p=d_j^p-d_i^p$ and $\Delta \mu_p=\mu_j^p-\mu_i^p$ denote the path-distance offset and directional-cosine offset of the $p$-th associated path pair from location $\boldsymbol{x}_i$ to location $\boldsymbol{x}_j$, respectively. The normalized similarity of the path components is given by
\par\begin{samepage}
\begin{equation}
\begin{aligned}
\eta_p(\Delta d_p,\Delta \mu_p)
&\triangleq e^{-j\frac{2\pi}{\lambda_c}\Delta d_p}
\biggl(\frac{1}{N_{\mathrm c}}\sum_{l=0}^{N_{\mathrm c}-1}
e^{-j2\pi \frac{l\Delta f}{c}\Delta d_p}\biggr)
\\
&\quad\cdot
\biggl(\frac{1}{N_{\mathrm r}}\sum_{m=0}^{N_{\mathrm r}-1}
e^{-j\pi m\Delta \mu_p}\biggr)\\[2pt]
&=
e^{-j\frac{2\pi}{\lambda_c}\Delta d_p}
\mathcal{D}_{N_{\mathrm c}}\!\bigl(\tfrac{\Delta f}{c}\Delta d_p\bigr)
\mathcal{D}_{N_{\mathrm r}}\!\bigl(\tfrac{\Delta \mu_p}{2}\bigr),
\end{aligned}
\label{eq:eta_p_exact}
\end{equation}
where the normalized one-sided Dirichlet kernel is defined as
\begin{equation}
\mathcal{D}_{N}(\xi)
\triangleq
\frac{1}{N}\sum_{n=0}^{N-1}e^{-j2\pi n\xi}
=
e^{-j\pi(N-1)\xi}
\frac{\sin(\pi N\xi)}
{N\sin(\pi\xi)},
\label{eq:normalized_dirichlet_kernel}
\end{equation}
\end{samepage}
with the values at removable singularities defined by continuity. For feature-based selection, we evaluate $\eta_{\mathrm{sys}}$ using \eqref{eq:eta_approx} and define the similarity between the multipath feature sets $\mathcal{Z}_i$ and $\mathcal{Z}_j$ as
\begin{equation}
\eta(\mathcal{Z}_i,\mathcal{Z}_j)
\triangleq
\left[\Re\!\left\{\eta_{\mathrm{sys}}(\boldsymbol{x}_i,\boldsymbol{x}_j)\right\}\right]_{+},
\label{eq:eta_struct}
\end{equation}
where $[z]_+\triangleq\max(z,0)$. Orthogonal or negatively aligned response embeddings are assigned zero similarity because they do not provide positive representative coverage under the adopted similarity-coverage criterion. Equations \eqref{eq:eta_approx} and \eqref{eq:eta_p_exact} show that the similarity is determined by path-distance offsets, directional-cosine offsets, and path gains through the MIMO-OFDM response model. With $B\triangleq N_{\mathrm c}\Delta f$, the first nonzero nulls of the frequency- and array-domain kernel magnitudes occur at $|\Delta d_p|=c/B$ and $|\Delta \mu_p|=2/N_{\mathrm r}$, respectively. Therefore, $\eta(\mathcal{Z}_i,\mathcal{Z}_j)$ provides a physically interpretable criterion for representative sampling based on multipath propagation features.

Unlike generic feature-set discrepancies such as Wasserstein distances, the proposed similarity does not compare multipath components solely as a set of propagation-feature vectors. Rather, it measures their similarity through the associated channel responses, thereby weighting path-distance, direction, and gain differences by their influence on the normalized response.

To quantify representative coverage, we adopt the squared similarity $\eta^2$ as the coverage contributed by one reference location. Since $\eta\in[0,1]$, this choice discounts weak matches relative to strong ones while preserving zero and unit coverage and the pairwise similarity ordering. The maximum of these contributions over an acquisition set defines the set-level coverage in \eqref{eq:similarity_coverage}.

\begin{table}[t]\centering\footnotesize
\renewcommand{\arraystretch}{1.2}
\caption{Correlation magnitudes between assessment measures and NMSE in the open-space scenario. Pearson and Spearman correlations follow \cite{pearson1895regression,spearman1904association}; the UMAP-based baseline uses UMAP embeddings \cite{mcinnes2018umap} following the wireless dataset-similarity framework in \cite{UMAP}.}
\setlength{\tabcolsep}{2pt}
\newlength{\corrshortrowheight}
\newlength{\corrlongrowheight}
\setlength{\corrshortrowheight}{2.1\baselineskip}
\setlength{\corrlongrowheight}{2.1\baselineskip}
\newcommand{\coefcell}[1]{\smash{\raisebox{-\dimexpr(\corrlongrowheight+\arrayrulewidth)/2\relax}{\begin{tabular}[c]{@{}c@{}}#1\end{tabular}}}}
\newcommand{\metriccell}[2]{\parbox[c][#1][c]{\linewidth}{\centering #2}}
\newcommand{\numcell}[2]{\parbox[c][#1][c]{\linewidth}{\centering #2}}
\begin{tabularx}{\dimexpr\columnwidth-4pt\relax}{@{}>{\centering\arraybackslash}m{1.25cm}|>{\centering\arraybackslash}X|>{\centering\arraybackslash}m{1.00cm}|>{\centering\arraybackslash}m{1.20cm}|>{\centering\arraybackslash}m{1.65cm}@{}}
\hline
\multirow{2}{*}{\makecell{\scriptsize\textbf{Correlation}\\\scriptsize\textbf{magnitude}}} & \multirow{2}{*}{\makecell{\textbf{Assessment}\\\textbf{measure}}}
& \multicolumn{3}{c}{\textbf{Models}} \\ \cline{3-5}
& & \textbf{CMixer} & \textbf{Res-CNN} & \textbf{Transformer} \\ \hline

\multirow{2}{*}{\coefcell{Pearson\\correlation}}
& \metriccell{\corrshortrowheight}{Multipath-feature\\\mbox{similarity coverage $\eta^2$}}
& \numcell{\corrshortrowheight}{\textbf{0.9366}} & \numcell{\corrshortrowheight}{\textbf{0.9166}} & \numcell{\corrshortrowheight}{\textbf{0.9051}} \\ \cline{2-5}
& \metriccell{\corrlongrowheight}{\mbox{UMAP-based latent-space}\\Euclidean distance}
& \numcell{\corrlongrowheight}{0.4727} & \numcell{\corrlongrowheight}{0.4894} & \numcell{\corrlongrowheight}{0.4404} \\ \hline

\multirow{2}{*}{\coefcell{Spearman\\correlation}}
& \metriccell{\corrshortrowheight}{Multipath-feature\\\mbox{similarity coverage $\eta^2$}}
& \numcell{\corrshortrowheight}{\textbf{0.8869}} & \numcell{\corrshortrowheight}{\textbf{0.8524}} & \numcell{\corrshortrowheight}{\textbf{0.8797}} \\ \cline{2-5}
& \metriccell{\corrlongrowheight}{\mbox{UMAP-based latent-space}\\Euclidean distance}
& \numcell{\corrlongrowheight}{0.5400} & \numcell{\corrlongrowheight}{0.6003} & \numcell{\corrlongrowheight}{0.5996} \\ \hline
\end{tabularx}
\label{table_eta_umap_nmse_corr}
\vspace{-1em}
\end{table}

\begin{figure*}[!t]
\centering
\makebox[\textwidth][c]{%
\subfloat[CMixer.]{%
\includegraphics[width=0.30\textwidth]{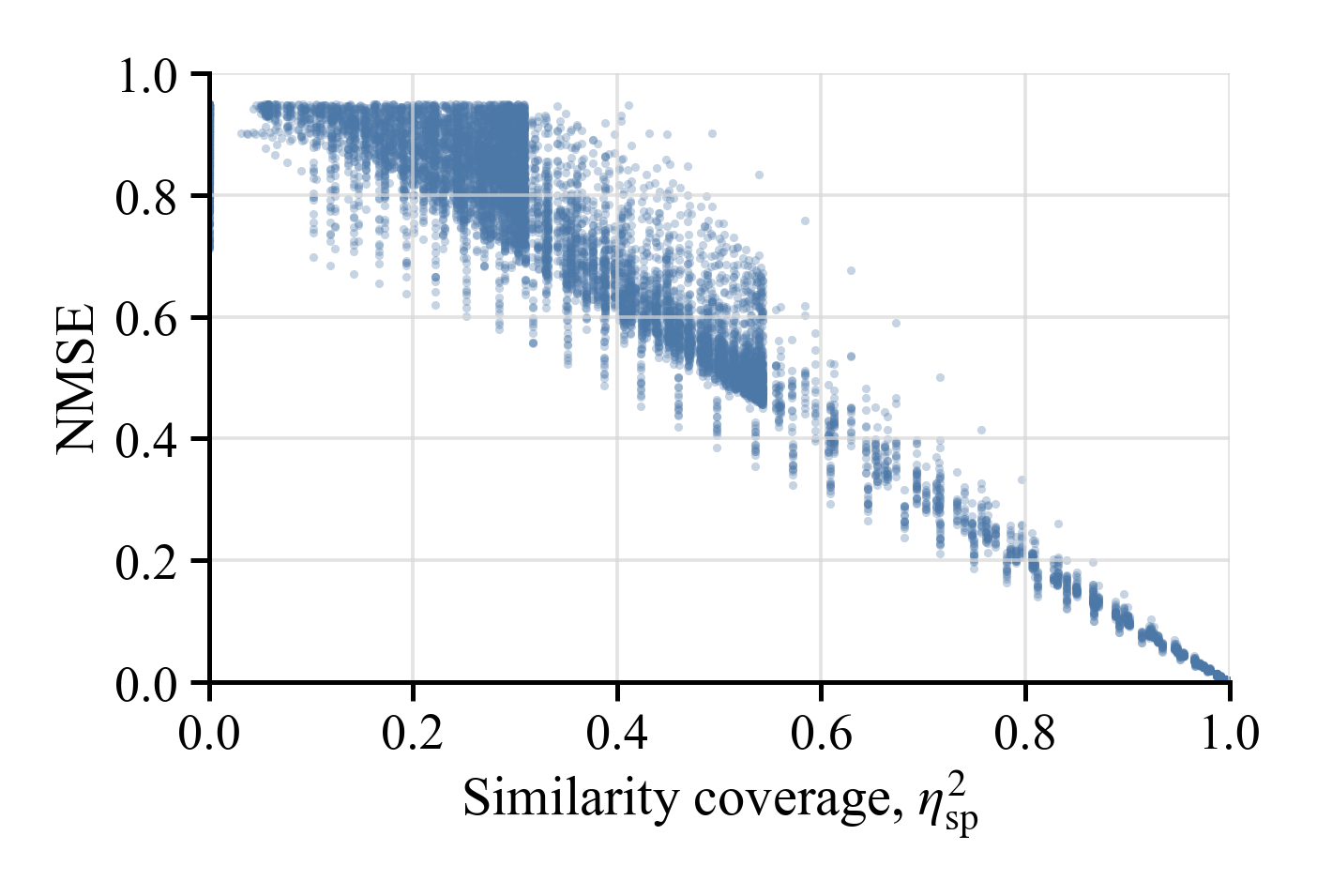}%
}\hspace{0.025\textwidth}%
\subfloat[Res-CNN.]{%
\includegraphics[width=0.30\textwidth]{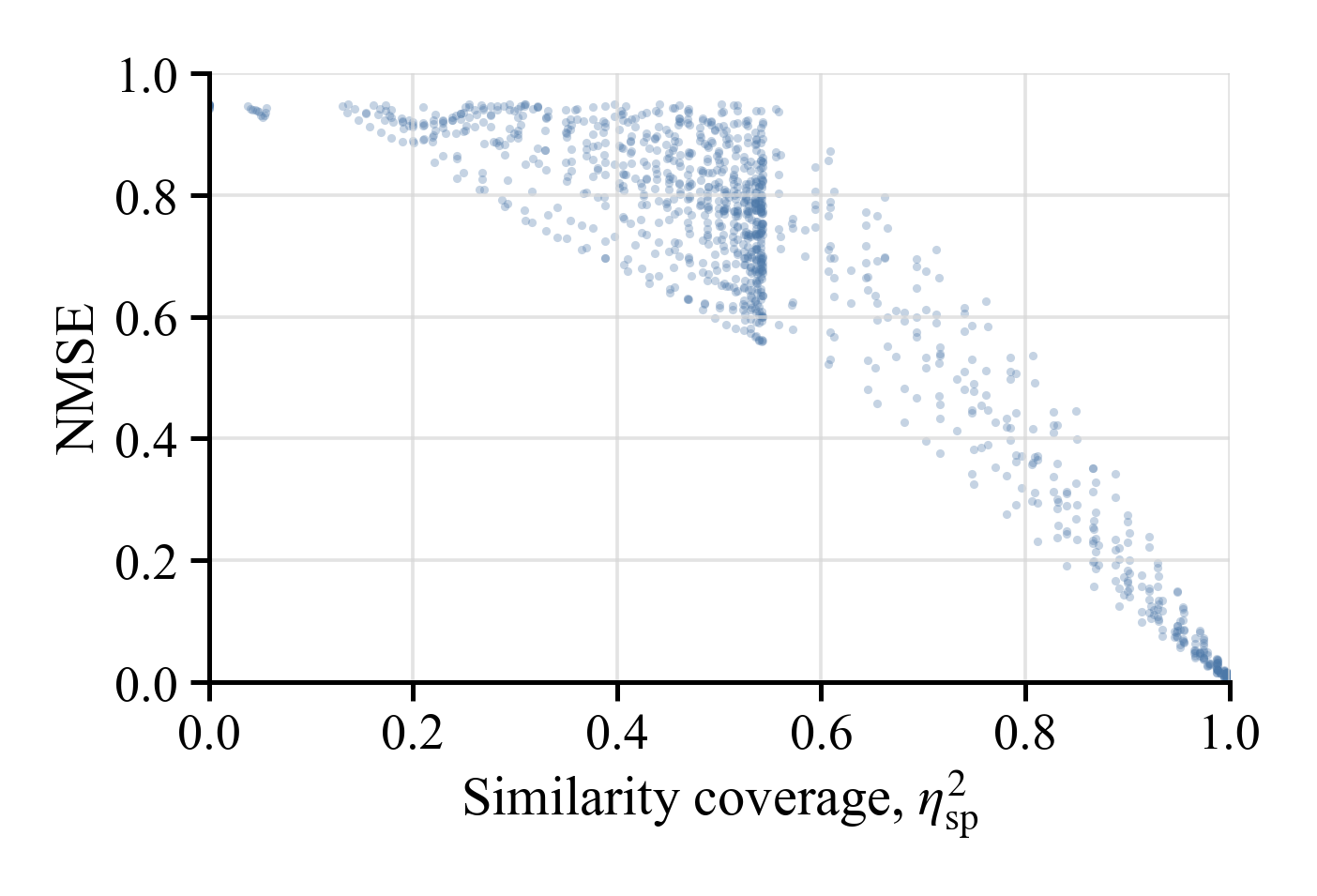}%
}\hspace{0.025\textwidth}%
\subfloat[Transformer.]{%
\includegraphics[width=0.30\textwidth]{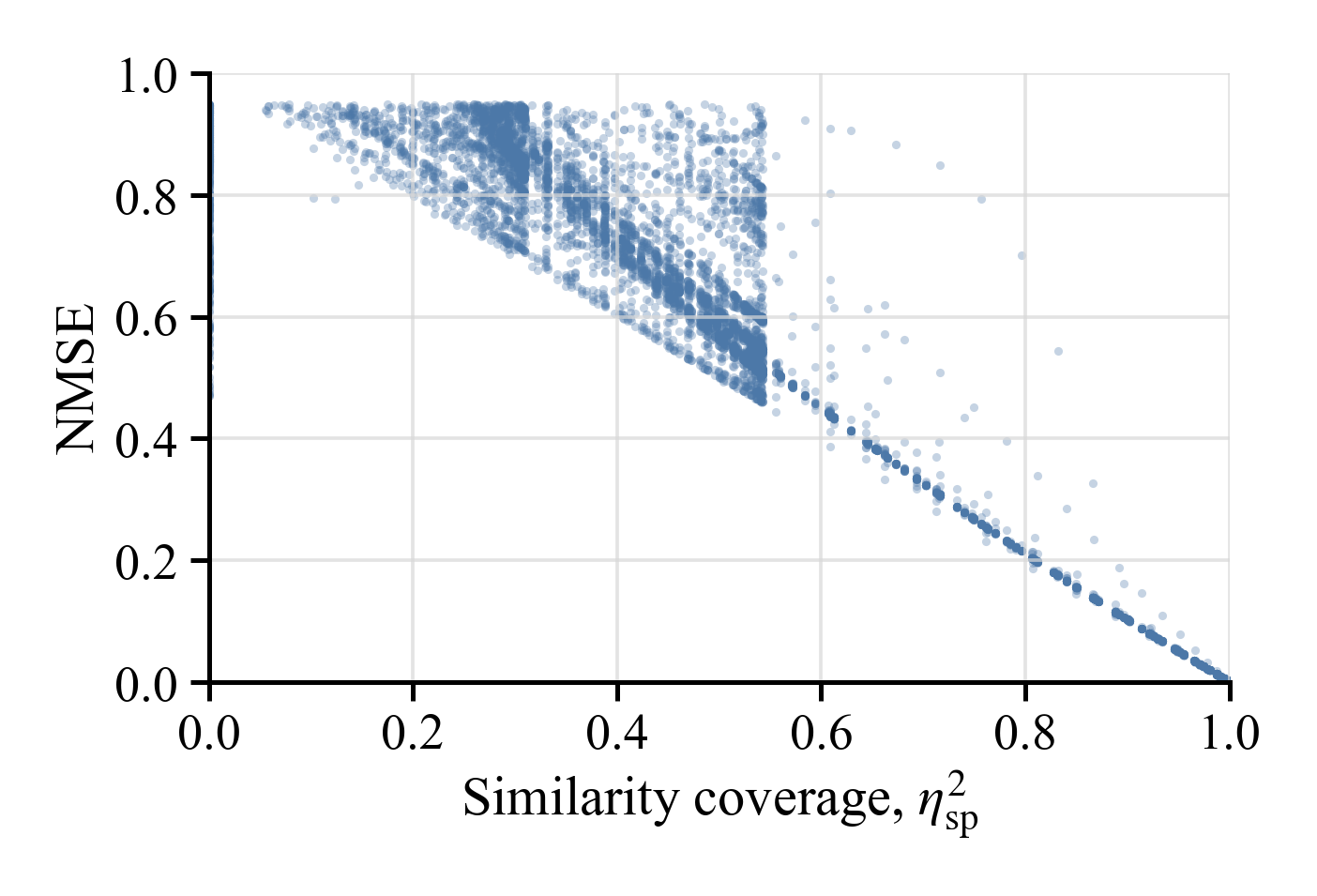}%
}%
}
\caption{Empirical validation of the proposed multipath-feature similarity coverage in a channel mapping task. The NMSE at test locations with neighborhood offsets from the training point is plotted against $\eta_{\mathrm{sp}}^2$, the squared single-path specialization of the similarity $\eta$ defined in~\eqref{eq:eta_struct}, for CMixer, Res-CNN, and Transformer, respectively. The consistent inverse trend across different architectures supports the use of the proposed coverage measure for similarity assessment and representative sampling.}
\label{fig:metric_validation}
\end{figure*}

As an empirical validation, we further examine the relation between the proposed multipath-feature similarity coverage and model generalization performance in a channel mapping task. Specifically, in an open-space scenario, we train the model using channel samples collected at different reference locations and generate test samples by introducing spatial offsets within the neighborhood of each training location. Fig.~\ref{fig:metric_validation} plots the NMSE at the displaced test locations against the corresponding multipath-feature similarity coverage $\eta^2$ for three representative model architectures, including CMixer~\cite{cmixer}, Res-CNN~\cite{li2020deepresidual}, and Transformer~\cite{vaswani2017attention}. The inverse trend in Fig.~\ref{fig:metric_validation}, together with the consistently high correlation magnitudes summarized in Table~\ref{table_eta_umap_nmse_corr}, indicates that lower similarity coverage is associated with higher transfer difficulty, and that this relation is not tied to a specific neural network architecture. Therefore, the proposed coverage measure can serve as a model-agnostic criterion for representative sampling.

It should be noted that \eqref{eq:eta_approx} is not restricted to comparing the similarity of multipath characteristics among locations within the same scenario. It can also be applied to those from different scenarios, thereby enabling the identification and exploitation of locally similar multipath propagation features across scenarios during multi-scenario training-data collection.

\subsection{Tail-Aware Sampling}
The response-induced similarity defined above provides a pairwise measure between candidate locations. To use this measure for representative sampling, we lift it from pairwise similarity to set-level coverage: a location is considered well represented if the acquisition set contains at least one location with a similar propagation-response pattern. For an acquisition set $\mathcal{X}^{\mathrm{sel}}_K\subseteq\mathcal{X}$, define
\begin{equation}
q_i(\mathcal{X}^{\mathrm{sel}}_K)
\triangleq
\max_{\boldsymbol{x}_j\in\mathcal{X}^{\mathrm{sel}}_K}\eta_{ij}^{2},
\qquad
\eta_{ij}\triangleq\eta(\mathcal{Z}_i,\mathcal{Z}_j),
\label{eq:similarity_coverage}
\end{equation}
where $q_i(\mathcal{X}^{\mathrm{sel}}_K)$ quantifies how well location $\boldsymbol{x}_i$ is covered by the most similar acquired location in $\mathcal{X}^{\mathrm{sel}}_K$ under the proposed multipath-feature similarity. It converts the pairwise response-induced similarity into a location-wise coverage score for a candidate acquisition set.

This coverage score provides a pre-acquisition proxy for tail reliability. Locations with small $q_i(\mathcal{X}^{\mathrm{sel}}_K)$ are weakly represented by the selected samples, because no acquired location provides a close propagation-response match; these locations are therefore more susceptible to localized generalization failures. We consequently focus on the lower tail of the coverage profile using the same tail fraction $\beta$ and tail size $m_\beta$ as in the error-tail objective. The representative-sampling problem is formulated as the measurement-free counterpart of the tail-error minimization in \eqref{eq:error_tail_sampling_problem}: instead of minimizing the largest realized prediction errors after model training, it maximizes the pre-acquisition coverage of the least-covered candidate locations,
\begin{equation}
\begin{aligned}
\max_{\mathcal{X}^{\mathrm{sel}}_K\subseteq\mathcal{X}} \quad
&\frac{1}{m_\beta}
\min_{\substack{\mathcal{T}\subseteq\mathcal{I}\\|\mathcal{T}|=m_\beta}}
\sum_{i\in\mathcal{T}} q_i(\mathcal{X}^{\mathrm{sel}}_K)\\
\text{s.t.}\quad
&|\mathcal{X}^{\mathrm{sel}}_K|=K.
\end{aligned}
\label{eq:tail_facility_location}
\end{equation}

In \eqref{eq:tail_facility_location}, the inner minimization identifies the lower-coverage tail associated with a given acquisition set $\mathcal{X}^{\mathrm{sel}}_K$. During construction, let $\mathcal{X}^{\mathrm{sel}}_k$ denote the set after $k$ selections, with $|\mathcal{X}^{\mathrm{sel}}_k|=k$ and $k=0,\ldots,K-1$. We maintain neighborhood-truncated coverage $\widetilde{q}_i$, updated only when $i$ lies in the selected candidate's neighborhood $\mathcal{N}(j)$. Let $\mathcal{T}_k$ contain the $m_\beta$ smallest current values of $\widetilde{q}_i$. Holding this tail set fixed, the solver scores each candidate by
\begin{align}
\Delta_{\mathrm{tail}}(\boldsymbol{x}_j\mid\mathcal{X}^{\mathrm{sel}}_k)
&=
\sum_{i\in \mathcal{T}_k\cap\mathcal{N}(j)}
\max\!\bigl(\eta_{ij}^{2}-\widetilde{q}_i,0\bigr).
\label{eq:tail_score}
\end{align}
This is a marginal coverage improvement, whose minimizing tail set can change after adding a candidate. We evaluate all candidates in $\mathcal{C}_k$ and select the one with the largest marginal coverage improvement.

The objective in \eqref{eq:tail_facility_location} is a tail-aware similarity-coverage criterion over the candidate locations, using the squared multipath-feature similarities $\eta_{ij}^{2}$ as pairwise coverage scores. The resulting cardinality-constrained problem remains combinatorial, and we therefore adopt a greedy heuristic that prioritizes the current low-coverage tail.

To avoid exhaustive gain evaluation at every iteration, we use a stochastic greedy selection heuristic inspired by scalable randomized subset-selection methods~\cite{mirzasoleiman2015lazier}, combining randomized candidate screening with local marginal coverage improvement evaluation. The key idea is twofold. First, instead of evaluating all remaining locations at each iteration, we randomly draw a small candidate subset for gain evaluation. Second, motivated by the sinc-type decay of the similarity metric derived in \eqref{eq:eta_p_exact}, we only evaluate the contribution of a candidate within its effective  neighborhood, where non-negligible multipath-feature similarity is expected.

Specifically, given the current selected set $\mathcal{X}^{\mathrm{sel}}_k$, we draw a candidate subset $\mathcal{C}_k$ uniformly without replacement from the remaining set $\mathcal{X}\setminus\mathcal{X}^{\mathrm{sel}}_k$, instead of exhaustively evaluating all remaining locations. Following the stochastic greedy strategy, we first set
\begin{equation}
\ell=\left\lceil \frac{N}{K}\log\frac{1}{\varepsilon}\right\rceil,
\end{equation}
where $\varepsilon\in(0,1)$ controls the candidate-subset size, and use the feasible candidate-subset size
\[
\ell_k=\min\!\left\{\ell,\left|\mathcal{X}\setminus\mathcal{X}^{\mathrm{sel}}_k\right|\right\}.
\]
We then sample $\mathcal{C}_k$ such that $|\mathcal{C}_k|=\ell_k$. To reduce computation, we restrict score evaluation and coverage updates to the union of the retained-path neighborhoods
\begin{equation}
\mathcal{N}(j)\triangleq
\left\{
i\in\mathcal{I}\ \middle|
\begin{array}{l}
\exists p\in\{1,\ldots,P^\star\},\\[1pt]
|\Delta d_{ij,p}|\le \frac{c}{B},\quad
|\Delta \mu_{ij,p}|\le \frac{2}{N_{\mathrm r}}
\end{array}
\right\},
\label{eq:physical_neighborhood}
\end{equation}
where $\Delta d_{ij,p}$ and $\Delta \mu_{ij,p}$ are the distance and directional-cosine offsets of the $p$-th paired path between locations $i$ and $j$. The bounds $c/B$ and $2/N_{\mathrm r}$ correspond to the first nonzero nulls of the frequency- and array-domain kernels in \eqref{eq:eta_p_exact}, and retain the dominant-feature offsets within the main coherence region for truncated gain evaluation. The resulting procedure is summarized in Algorithm~\ref{alg:rep_sampling}.

\begin{algorithm}[t]
\caption{Stochastic Tail-$\beta$ Representative Sampling}
\label{alg:rep_sampling}
\begin{algorithmic}[1]
\STATE \textbf{Input:} Candidate set $\mathcal{X}$ indexed by $\mathcal{I}=\{1,\ldots,N\}$, sampling budget $K$, pairwise coverage scores $\{\eta_{ij}^{2}\}$, candidate-screening parameter $\varepsilon$, tail fraction $\beta$
\STATE \textbf{Initialize:} $\mathcal{X}^{\mathrm{sel}}_0\leftarrow \emptyset$, $\widetilde{q}_i\leftarrow 0,\ \forall i\in\mathcal{I}$
\STATE Compute $\ell=\left\lceil \frac{N}{K}\log\frac{1}{\varepsilon}\right\rceil$ and $m_\beta=\lceil \beta N\rceil$
\FOR{$k=0$ to $K-1$}
    \STATE Set $\ell_k\leftarrow \min\!\left\{\ell,\left|\mathcal{X}\setminus\mathcal{X}^{\mathrm{sel}}_k\right|\right\}$
    \STATE Uniformly sample without replacement a candidate subset $\mathcal{C}_k\subseteq\mathcal{X}\setminus\mathcal{X}^{\mathrm{sel}}_k$ with $|\mathcal{C}_k|=\ell_k$
    \STATE Let $\mathcal{T}_k$ contain the $m_\beta$ smallest current values of $\widetilde{q}_i$
    \FOR{each $\boldsymbol{x}_j\in\mathcal{C}_k$}
        \STATE Determine $\mathcal{N}(j)$ using \eqref{eq:physical_neighborhood}
        \STATE Compute the marginal coverage improvement $\Delta_{\mathrm{tail}}(\boldsymbol{x}_j\mid\mathcal{X}^{\mathrm{sel}}_k)$ using \eqref{eq:tail_score}
    \ENDFOR
    \STATE Choose $j_k^\star$ with the largest score; break ties by the total coverage increment over $\mathcal{N}(j)$, then by candidate order
    \STATE $\mathcal{X}^{\mathrm{sel}}_{k+1}\leftarrow \mathcal{X}^{\mathrm{sel}}_k\cup\{\boldsymbol{x}_{j_k^\star}\}$
    \FOR{each $i\in\mathcal{N}(j_k^\star)$}
        \STATE $\widetilde{q}_i\leftarrow \max(\widetilde{q}_i,\eta_{ij_k^\star}^{2})$
    \ENDFOR
\ENDFOR
\STATE \textbf{Output:} Selected sampling locations $\mathcal{X}^{\mathrm{sel}}_K$
\end{algorithmic}
\end{algorithm}

In Algorithm~\ref{alg:rep_sampling}, $\widetilde{q}_i$ is a lower approximation to the full similarity coverage in \eqref{eq:similarity_coverage}. The Tail-$\beta$ score prioritizes poorly represented locations, while candidate screening and neighborhood truncation reduce computation. All sampled candidates are evaluated at each iteration, and the current tail is obtained by partial sorting. 

\section{Numerical Experiments}
In this section, we evaluate the proposed measurement-free representative sampling framework in channel mapping task in multiple scenarios. We first introduce the experimental settings, including the communication scenarios, recovery task, performance metrics, benchmarks, and training configurations. We then present the experimental results from three complementary perspectives: multi-architecture generalization performance, the similarity-coverage mechanism behind the observed gains, and scenario-wise reliability under a shared training-data budget.

\subsection{Experiment Settings}

\begin{figure}[!t]
\centering
\includegraphics[width=\columnwidth]{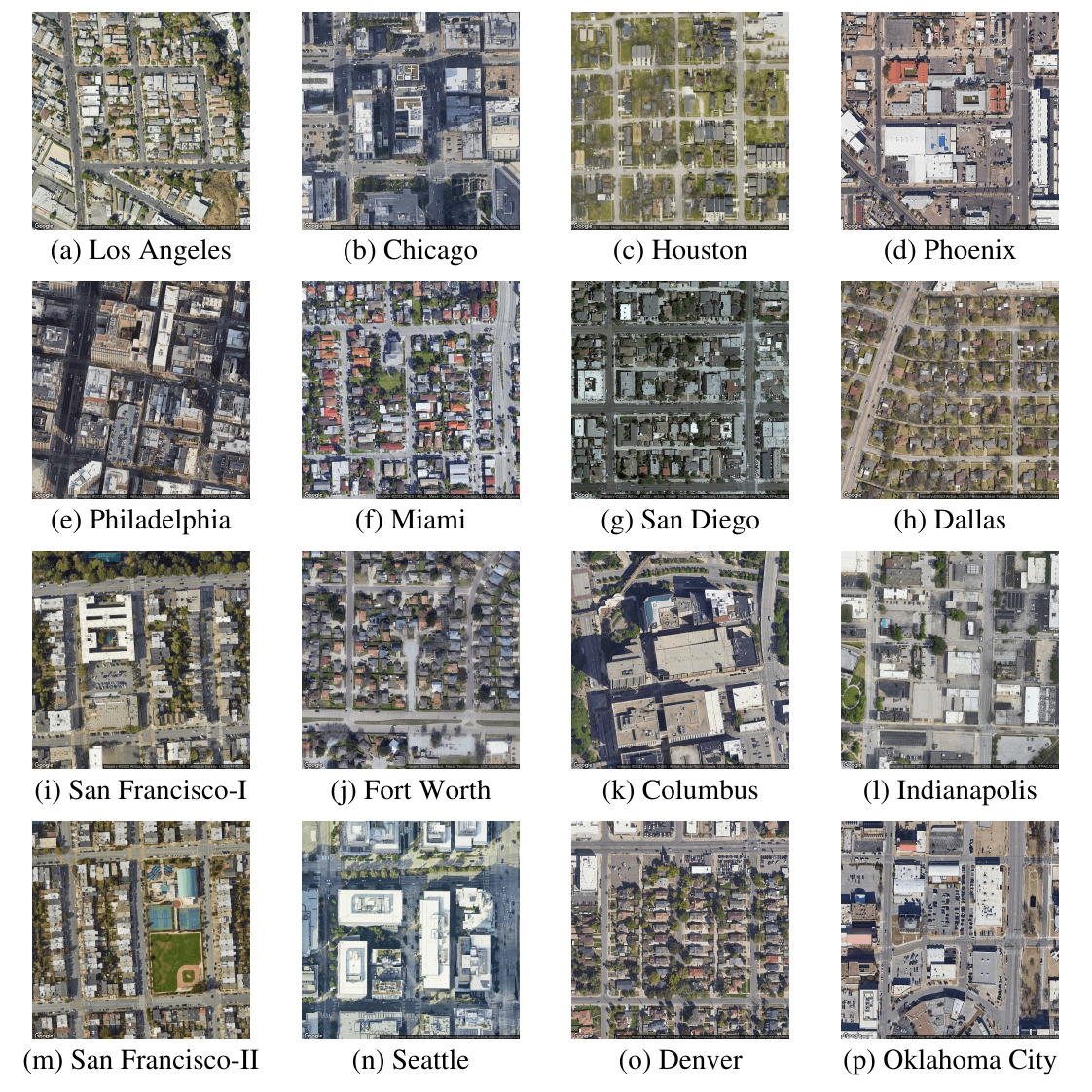}
\caption{Satellite images of the 16 urban scenarios. Panels (i) and (m) show distinct areas of San Francisco.}
\label{fig_scenarios}
\end{figure}

\subsubsection{Communication Scenarios}

We consider 16 diverse urban scenarios drawn from major U.S. cities to evaluate multi-scenario generalization, as shown in Fig.~\ref{fig_scenarios}. Each scenario covers an area on the order of a few hundred meters and includes buildings with concrete material properties. For each scenario, we gather OpenStreetMap (OSM) data for outdoor environments and then employ the open-source Sionna platform to perform ray tracing at the 3.5\,GHz band. The system bandwidth is set to 40\,MHz and divided into 32 subcarriers, and the BS is equipped with a 32-element uniform linear array (ULA). In each scenario, 20,000 user locations are randomly sampled, resulting in 320,000 candidate channel samples over all scenarios.

\subsubsection{Channel Mapping Task and Performance Metrics}

We conduct experiments on a scalable channel mapping task, where partial subchannels (6 antennas $\times$ 6 subcarriers) are used to reconstruct the full 32-antenna $\times$ 32-subcarrier MIMO-OFDM channels. By learning the underlying spatial and frequency correlations, the model infers the unobserved subchannels from the limited known subchannels, thereby reducing the number of observed channel entries. 

The location-wise normalized mean square error (NMSE) at an evaluated location $i$ with nonzero true channel $\mathbf{H}_i$ is defined as
\begin{equation}
\mathrm{NMSE}_i =
\frac{\|\mathbf{H}_i - \widehat{\mathbf{H}}_i\|_{F}^2}
     {\|\mathbf{H}_i\|_{F}^2},
\end{equation}
where $\widehat{\mathbf{H}}_i$ is the predicted CSI and $\|\cdot\|_F$ is the Frobenius norm. Averaging $\mathrm{NMSE}_i$ over evaluated locations yields the mean NMSE. A lower NMSE indicates more accurate channel recovery. In addition to mean NMSE, we report upper-tail percentiles of the location-wise NMSE and scenario-wise reliable-area ratios. These metrics are used because the central question of this work is whether the limited training budget suppresses poorly generalized locations and scenarios.

\subsubsection{Benchmarks and Training Settings}

We evaluate whether representative sampling can improve channel recovery when the training budget must be shared by multiple heterogeneous propagation environments. The evaluation follows a global multi-scenario protocol: the candidate pool is formed by the union of all user locations from the 16 urban scenarios, the sampler selects a single global training set under a prescribed budget $K$, and the trained channel-recovery model is tested on the remaining user locations across all scenarios. This protocol is stricter than training and testing each scenario independently, because the sampler must decide not only which locations are informative, but also how the limited budget should be distributed among scenarios with different propagation complexity.

The detailed configuration is summarized in Table~\ref{tab:multi_scenario_sim_settings}. For the scaling experiment, we vary the global training-sample budget over $K\in\{24000,32000,48000,64000,96000,128000\}$ and compare representative sampling with random sampling and spatial-uniform sampling for all three network architectures. Unless otherwise specified, the candidate-screening parameter is $\varepsilon=0.1$ and the tail fraction is $\beta=0.05$, so that the acquisition process prioritizes the lowest-covered $5\%$ of candidate locations. The same value of $\beta$ is used for all sampling budgets and network architectures.

The recovery networks in Table~\ref{tab:network_architecture_training_configs} are used to examine whether the gains from representative sampling persist across different network architectures. The depth and width of each network are set separately to provide sufficient modeling capacity for channel recovery. For each architecture and training-sample budget, all sampling strategies use the same network configuration, loss function, optimizer, learning-rate schedule, number of training epochs, and evaluation procedure. Sampling gains are therefore assessed within each architecture.

\begin{table}[!t]
\caption{\small Parameter settings for the multi-scenario channel datasets.}
\centering
\footnotesize
\setlength{\tabcolsep}{2.5pt}
\renewcommand{\arraystretch}{1.02}
\begin{tabularx}{\columnwidth}{@{}p{0.38\columnwidth}X@{}}
\toprule
\textbf{Parameters} & \textbf{Value} \\
\midrule
Building material & Concrete \\
User locations & 20,000 per scenario; 320,000 in total \\
Center frequency & $3.5\,\mathrm{GHz}$ \\
Bandwidth & $40\,\mathrm{MHz}$ \\
Antenna array form & ULA \\
Number of BS antennas ($N_{\mathrm r}$) & 32 \\
Number of subcarriers ($N_{\mathrm c}$) & 32 \\
Observed partial channel & $6$ BS antennas $\times$ $6$ subcarriers \\
Complete channel & $32$ BS antennas $\times$ $32$ subcarriers \\
Sampling schemes & Representative, spatial-uniform, and random sampling \\
Training sample budgets ($K$) & $24000$, $32000$, $48000$, $64000$, $96000$, and $128000$ over all scenarios \\
Testing data & Non-selected channel samples across the 16 scenarios\\
\bottomrule
\end{tabularx}
\label{tab:multi_scenario_sim_settings}
\end{table}

\begin{table}[!t]
\caption{\small Parameter settings for recovery networks and benchmarks.}
\centering
\scriptsize
\setlength{\tabcolsep}{2.4pt}
\renewcommand{\arraystretch}{1.05}
\begin{tabularx}{\columnwidth}{@{}>{\raggedright\arraybackslash}p{0.30\columnwidth}>{\raggedright\arraybackslash}X@{}}
\toprule
\textbf{Parameters} & \textbf{Value} \\
\midrule
Batch size & $512$, $1024$, and $2048$ for $K=24\mathrm{k}$, $K\in\{32\mathrm{k},48\mathrm{k},64\mathrm{k}\}$, and $K\in\{96\mathrm{k},128\mathrm{k}\}$, respectively \\
Learning rate & $1\times10^{-3}$ (multiply by $0.2$ every $1000$ epochs after the $2000$th epoch) \\
Training epochs & $6000$ \\
Loss function & MSE \\
Optimizer & Adam \\
Structure parameters of CMixer & Number of CMixer blocks $=12$; feed-forward expansion ratio $=2$; number of trainable parameters $=0.411$M \\
Structure parameters of Transformer & Pre-normalized encoder; number of layers $=8$; model dimension $=192$; number of attention heads $=8$; feed-forward dimension $=768$; number of trainable parameters $=3.600$M \\
Structure parameters of Res-CNN & Number of residual blocks $=5$; number of feature channels $=256$; number of trainable parameters $=6.062$M \\
\bottomrule
\end{tabularx}
\label{tab:network_architecture_training_configs}
\end{table}

\subsection{Performance Evaluation}

\subsubsection{Multi-Architecture Generalization Performance}

\begin{figure*}[t]
\centering
\includegraphics[width=0.9\textwidth]{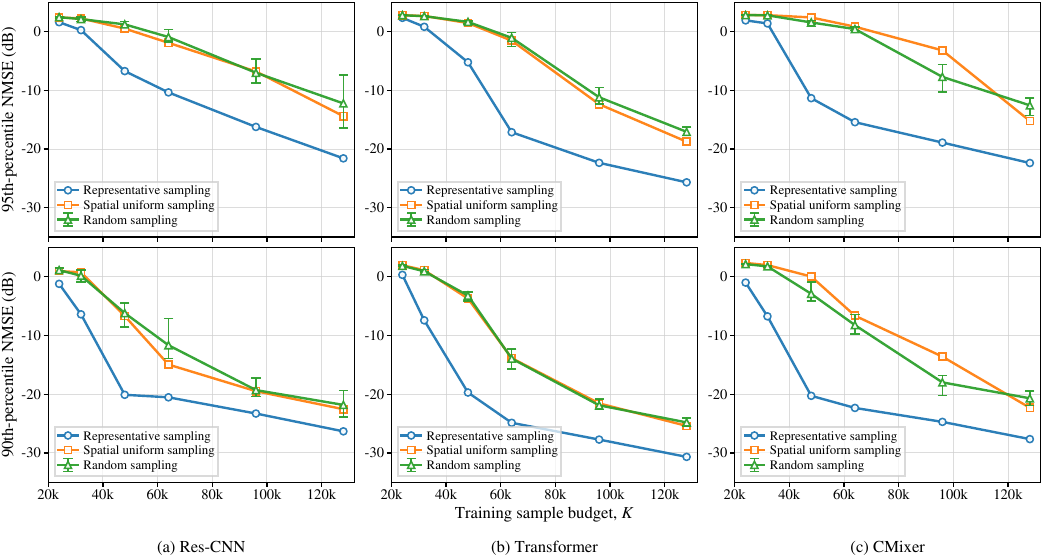}
\caption{Upper-tail evaluation NMSE versus the number of training samples $K$ in the multi-scenario experiment, reported in dB as $10\log_{10}(\mathrm{NMSE})$. The top and bottom rows report the 95th and 90th percentiles of the location-wise NMSE, respectively, for (a) Res-CNN, (b) Transformer, and (c) CMixer. The random-sampling curves show the mean over five sampling seeds, with error bars indicating the minimum and maximum. }
\label{fig:multi_scenario_nmse_scaling}
\end{figure*}

Fig.~\ref{fig:multi_scenario_nmse_scaling} summarizes how the upper tail of the location-wise evaluation NMSE changes as the global training budget increases. The dB-scale vertical axis makes the separation between curves directly correspond to dB-level NMSE reduction. In the Res-CNN panel, representative sampling lowers both the 95th and 90th NMSE percentiles relative to spatial-uniform sampling across all tested budgets. The Transformer and CMixer panels include all three sampling strategies, where representative sampling consistently lowers both tail percentiles relative to spatial-uniform and random sampling, with 95th-percentile gains reaching more than 10 dB at several training budgets. The consistent 90th-percentile improvement further shows that the gain is not confined to a small number of extreme outliers. The corresponding scaling laws from the completed multi-architecture matrix are summarized in Table~\ref{tab:global_s1_improved_mean_nmse_power_law_fit}.

The fitted scaling laws provide a compact quantitative description of the data-efficiency differences among the sampling strategies. Specifically, we fit $\overline{\mathrm{NMSE}}(K)=a(K/10^4)^{-b}$ and report the resulting scaling expressions in Table~\ref{tab:global_s1_improved_mean_nmse_power_law_fit}. The upper-tail percentiles are reported separately in Fig.~\ref{fig:multi_scenario_nmse_scaling}. The fitted curves show that representative sampling achieves the lowest mean NMSE at every tested budget for all three architectures. For CMixer, the representative sampler obtains the steepest decay exponent, $b=1.530$, compared with $b=1.077$ for spatial-uniform sampling and $b=1.078$ for random sampling. The same scaling-rate advantage appears for the Transformer, where the representative exponent is $b=1.600$, larger than $b=1.290$ and $b=1.194$ for spatial-uniform and random sampling, respectively. For Res-CNN, representative sampling likewise achieves lower mean NMSE at every tested budget and a larger fitted decay exponent, with $b=1.341$ compared with $b=1.015$ for spatial-uniform sampling. Thus, across all three recovery architectures, representative sampling yields both lower mean NMSE and a larger fitted decay exponent than the evaluated baselines, supporting improved sample efficiency under the tested training configurations. These exponents describe the empirical scaling over the tested budget range and do not establish a universal asymptotic rate.

\begin{table}[!t]\scriptsize
\renewcommand{\arraystretch}{1.18}
\caption{\small Empirical scaling laws of mean NMSE versus global training-sample budget across the three reported architectures.}
\begin{center}
\setlength{\tabcolsep}{2.1pt}
\begin{tabularx}{\columnwidth}{@{}p{0.15\columnwidth}p{0.20\columnwidth}Xc@{}}
\toprule
Model & Sampling & Fitted scaling law & $R^2$ \\
\midrule
\multirow{3}{*}{CMixer} & Rep. & $\overline{\mathrm{NMSE}}=0.492(K/10^4)^{-1.530}$ & $0.9806$\\
 & Spatial uniform & $\overline{\mathrm{NMSE}}=0.717(K/10^4)^{-1.077}$ & $0.9525$\\
 & Random & $\overline{\mathrm{NMSE}}=0.634(K/10^4)^{-1.078}$ & $0.9731$\\
\midrule
\multirow{3}{*}{Transformer} & Rep. & $\overline{\mathrm{NMSE}}=0.582(K/10^4)^{-1.600}$ & $0.9969$\\
 & Spatial uniform & $\overline{\mathrm{NMSE}}=0.747(K/10^4)^{-1.290}$ & $0.9902$\\
 & Random & $\overline{\mathrm{NMSE}}=0.652(K/10^4)^{-1.194}$ & $0.9935$\\
\midrule
\multirow{3}{*}{Res-CNN} & Rep. & $\overline{\mathrm{NMSE}}=0.414(K/10^4)^{-1.341}$ & $0.9912$\\
 & Spatial uniform & $\overline{\mathrm{NMSE}}=0.453(K/10^4)^{-1.015}$ & $0.9256$\\
 & Random & $\overline{\mathrm{NMSE}}=0.465(K/10^4)^{-1.082}$ & $0.9981$\\
\bottomrule
\end{tabularx}
\end{center}
\vspace{-2pt}
\emph{Note:} Rep., Spatial uniform, and Random denote representative, spatial-uniform, and random sampling, respectively.
\label{tab:global_s1_improved_mean_nmse_power_law_fit}
\end{table}

\subsubsection{Similarity-Coverage Mechanism}

Unless otherwise noted, the mechanism-level and scenario-wise visualizations below are generated from the experiments using the Transformer-based reconstruction model under the same multi-scenario protocol. Holding the network architecture fixed allows these figures to focus on how the sampling strategy reshapes similarity coverage, location-wise error distributions, spatial error patterns, and scenario-level reliability, while cross-network-architecture performance trends are reported separately in Fig.~\ref{fig:multi_scenario_nmse_scaling} and Table~\ref{tab:global_s1_improved_mean_nmse_power_law_fit}.

\begin{figure}[!t]
\centering
\includegraphics[width=\columnwidth]{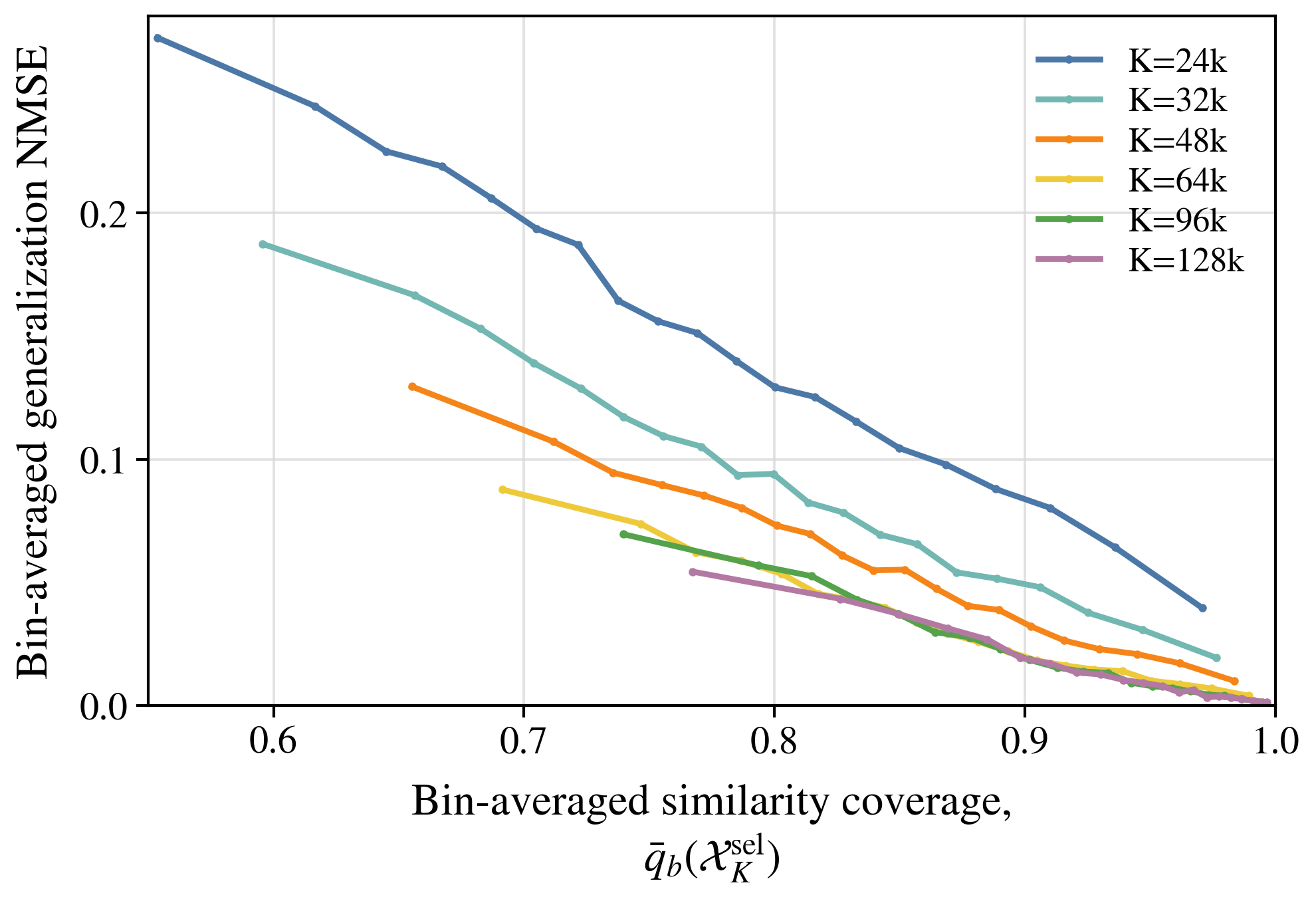}
\caption{Bin-averaged generalization NMSE of the Transformer-based CSI reconstruction model versus similarity coverage under different training-sample budgets. Evaluated locations across the 16 scenarios are partitioned into 20 bins according to their coverage values $q_i(\mathcal{X}^{\mathrm{sel}}_K)$, and each point reports the bin-averaged similarity coverage and generalization NMSE.}
\label{fig:coverage_nmse_bins}
\end{figure}

\begin{figure*}[!t]
\centering
\subfloat[Random: similarity coverage.]{%
\includegraphics[width=0.3\textwidth]{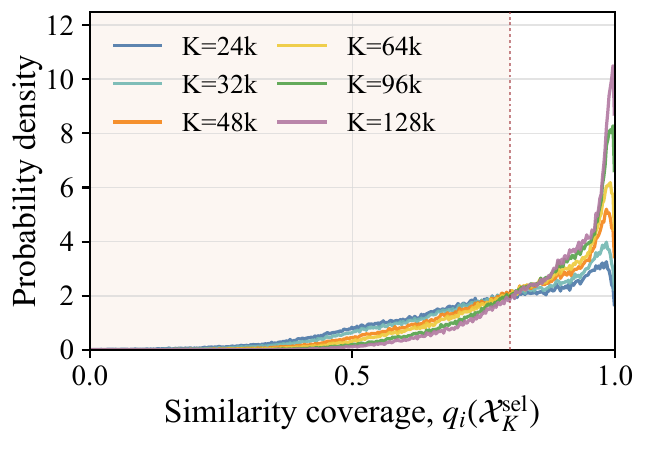}%
}%
\subfloat[Spatial uniform: similarity coverage.]{%
\includegraphics[width=0.3\textwidth]{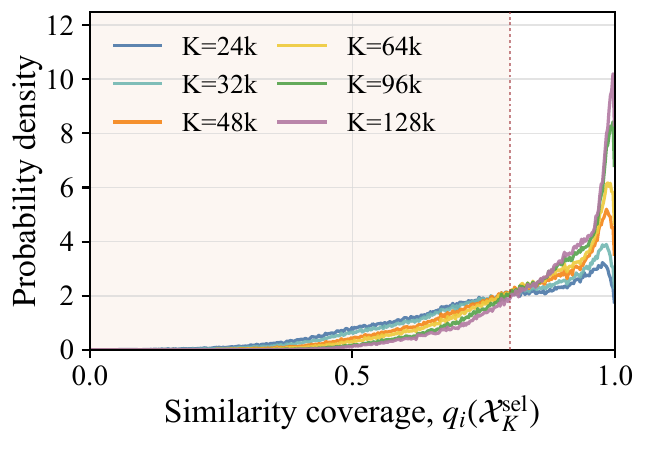}%
}%
\subfloat[Representative: similarity coverage.]{%
\includegraphics[width=0.3\textwidth]{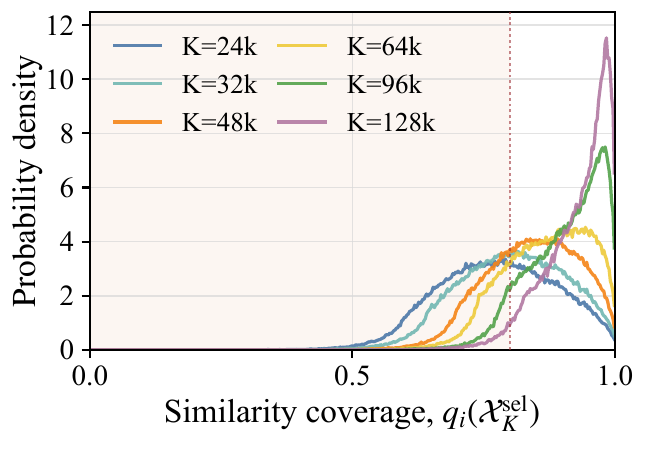}%
}\\[-0.2em]
\subfloat[Random: location-wise NMSE.]{%
\includegraphics[width=0.3\textwidth]{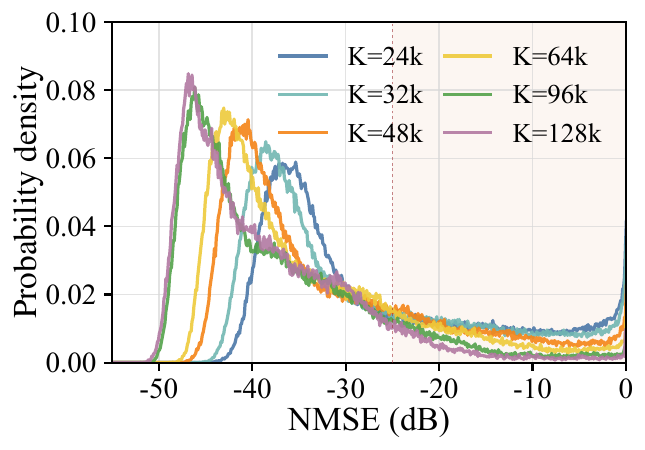}%
}%
\subfloat[Spatial uniform: location-wise NMSE.]{%
\includegraphics[width=0.3\textwidth]{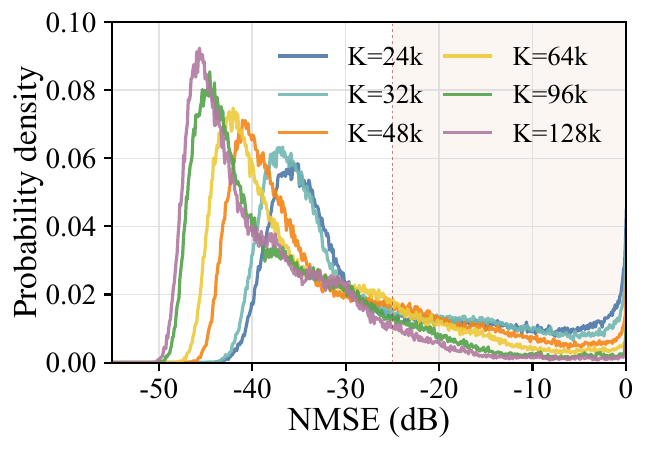}%
}%
\subfloat[Representative: location-wise NMSE.]{%
\includegraphics[width=0.3\textwidth]{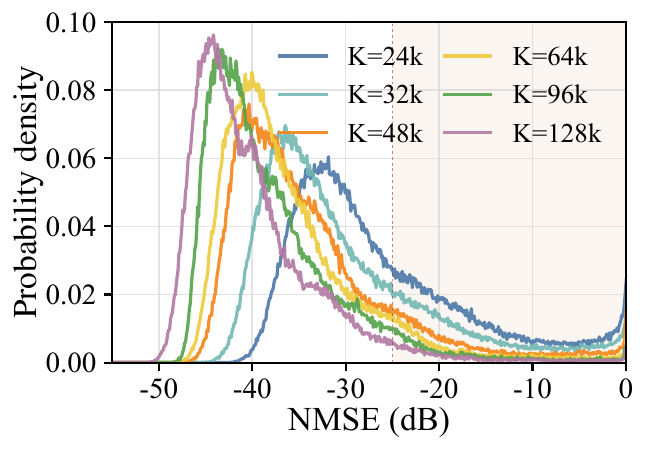}%
}
\caption{Evolution of the empirical probability density functions of multipath-feature similarity coverage and location-wise generalization error for the Transformer-based CSI reconstruction model as the training-sample budget $K$ increases, under random, spatial-uniform, and representative sampling. Panels (a)--(c) show the empirical probability density functions of the similarity coverage $q_i(\mathcal{X}^{\mathrm{sel}}_K)$, whereas panels (d)--(f) show the empirical probability density functions of the corresponding location-wise NMSE after dB conversion, $10\log_{10}(\mathrm{NMSE})$. The shaded intervals, bounded by thin dashed lines, indicate the displayed low-coverage and high-error tail ranges.}
\label{fig:coverage_nmse_distributions}
\end{figure*}

To examine the location-level mechanism underlying the observed tail improvement, Fig.~\ref{fig:coverage_nmse_bins} first relates the proposed multipath-similarity coverage to the resulting generalization error by grouping evaluated locations across the 16 scenarios into 20 bins according to their coverage values $q_i(\mathcal{X}^{\mathrm{sel}}_K)$. Here, $q_i(\mathcal{X}^{\mathrm{sel}}_K)$ measures the multipath-similarity coverage provided by the selected training set for location $i$. The bin-averaged generalization NMSE decreases approximately monotonically with increasing similarity coverage for every evaluated value of $K$, indicating that the proposed coverage measure provides a physically meaningful proxy for location-wise generalization difficulty. Fig.~\ref{fig:coverage_nmse_distributions} then compares how the coverage and error distributions evolve with $K$ under random sampling, spatial-uniform sampling, and representative sampling. The different density scales reflect the concentration of similarity coverage within $[0,1]$ and the spread of NMSE over tens of dB; the densities are expressed per unit coverage and per dB, respectively. As $K$ increases, the representative-sampling coverage distribution shifts more strongly toward higher values and leaves less probability mass in the low-coverage tail; correspondingly, its generalization-NMSE distribution shifts toward lower values and contracts the high-error tail more clearly than the two baselines. These coupled distributional changes are consistent with the proposed tail-aware sampling objective, which prioritizes candidates that provide the largest marginal coverage improvement over the currently lowest-covered $5\%$ of locations. By repeatedly filling residual coverage deficiencies, the proposed method preferentially mitigates the locations most susceptible to poor generalization, thereby improving the reliability of multi-scenario generalization rather than merely reducing its average error.

\subsubsection{Scenario-Wise Generalization Reliability}

\begin{figure*}[!t]
\centering
\includegraphics[width=0.9\textwidth]{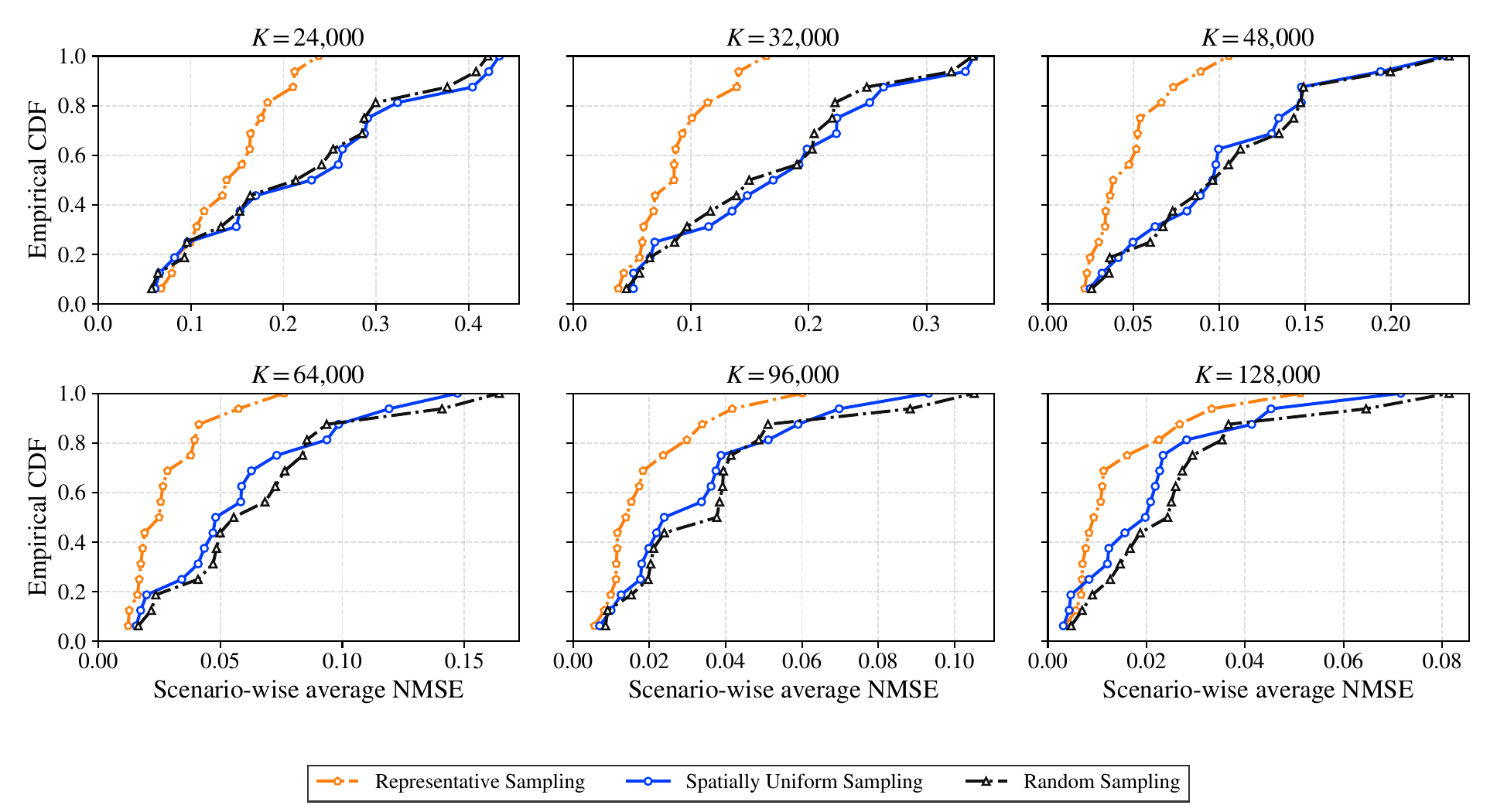}
\caption{Empirical CDF of the scenario-wise average NMSE of the Transformer-based CSI reconstruction model over the 16 scenarios under different global training-sample budgets. Each point corresponds to the average NMSE of one scenario.}
\label{fig:NMSE vs CDF}
\end{figure*}

Fig.~\ref{fig:NMSE vs CDF} further presents the empirical cumulative distribution of the scenario-wise average NMSE over the 16 scenarios for $K$ ranging from $24000$ to $128000$. Each curve characterizes how the generalization error is distributed across heterogeneous scenarios under a given sampling budget. Each point on the curve corresponds to the average NMSE achieved in one scenario. It can be observed that across all evaluated values of $K$, the CDF curves of the proposed representative sampling are generally shifted toward lower NMSE values relative to those of spatial uniform sampling and random sampling. More importantly, the separation is particularly evident at the upper quantiles of the distributions: the representative-sampling curves approach unit cumulative probability at substantially lower NMSE values, indicating a consistent reduction in the high-NMSE tail associated with the most poorly generalized scenarios. This result further confirms that selecting samples according to multipath propagation similarity effectively improves the reliability of generalization performance across heterogeneous scenarios.

\begin{figure}[!t]
\centering
\includegraphics[width=\columnwidth]{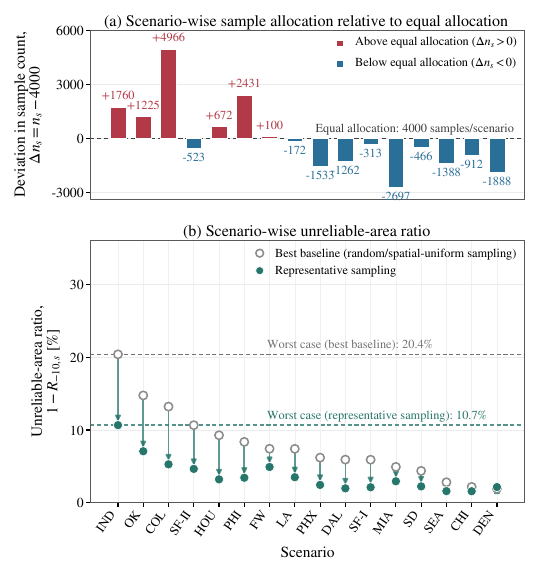}
\caption{Scenario-level sample allocation and unreliable-area comparison for the Transformer-based CSI reconstruction model under the fixed global budget $K=64{,}000$. Both panels report per-scenario quantities. Panel (a) reports the deviation in representative-sampling sample count from equal per-scenario allocation, $\Delta n_s=n_s-4000$. Panel (b) compares the unreliable-area ratio $(1-R_{-10,s})$ [\%], where $R_{-10,s}=\Pr(\mathrm{NMSE}_{s}\le -10\,\mathrm{dB})$, against the best baseline selected from random sampling and spatial-uniform sampling.}
\label{fig:difficult_allocation_unreliable_area}
\end{figure}

\begin{table*}[!t]
\centering
\caption{Per-scenario reliable-area and mean NMSE results of the Transformer-based CSI reconstruction model for all 16 urban scenarios under the global training-sample budget $K=64{,}000$. Scenarios follow the order in Fig.~\ref{fig:difficult_allocation_unreliable_area}, sorted by the best-baseline unreliable-area ratio.}
\label{tab:scenario_nmse_reliability_summary}
\footnotesize
\setlength{\tabcolsep}{1.4pt}
\renewcommand{\arraystretch}{0.98}
\begin{tabular}{@{}l*{3}{c}@{\hspace{2pt}}c@{\hspace{2pt}}*{3}{c}@{\hspace{2pt}}*{3}{c}@{\hspace{2pt}}*{3}{c}@{\hspace{2pt}}*{3}{c}@{}}
\toprule
\multirow{2}{*}{Scenario}
& \multicolumn{3}{c}{Sample allocation}
& \multicolumn{1}{c}{$\Delta n_s$}
& \multicolumn{3}{c}{$R_{-10\,\mathrm{dB}}$ [\%] $\uparrow$}
& \multicolumn{3}{c}{$R_{-15\,\mathrm{dB}}$ [\%] $\uparrow$}
& \multicolumn{3}{c}{$R_{-20\,\mathrm{dB}}$ [\%] $\uparrow$}
& \multicolumn{3}{c}{\makecell{Mean NMSE\\{[dB]} $\downarrow$}} \\
\cmidrule(lr){2-4}\cmidrule(lr){5-5}\cmidrule(lr){6-8}\cmidrule(lr){9-11}\cmidrule(lr){12-14}\cmidrule(l){15-17}
& Random & \makecell{Spatial\\uniform} & Rep. & \makecell{Rep.\\$-$4000} & Random & \makecell{Spatial\\uniform} & Rep. & Random & \makecell{Spatial\\uniform} & Rep. & Random & \makecell{Spatial\\uniform} & Rep. & Random & \makecell{Spatial\\uniform} & Rep. \\
\midrule

Indianapolis & 4218 & 4000 & 5760 & +1760 & 76.6 & 79.6 & \textbf{89.3} & 68.0 & 71.4 & \textbf{86.2} & 57.1 & 59.1 & \textbf{81.0} & -6.6 & -7.0 & \textbf{-9.8} \\
Oklahoma & 3807 & 4000 & 5225 & +1225 & 82.5 & 85.2 & \textbf{92.9} & 77.5 & 80.5 & \textbf{91.4} & 68.3 & 70.3 & \textbf{88.8} & -6.8 & -7.5 & \textbf{-10.6} \\
Columbus & 4178 & 4000 & 8966 & +4966 & 86.8 & 86.6 & \textbf{94.7} & 78.1 & 78.5 & \textbf{92.8} & 61.5 & 61.3 & \textbf{88.4} & -8.9 & -8.7 & \textbf{-12.3} \\
San Francisco-II & 4278 & 4000 & 3477 & -523 & 89.3 & 88.5 & \textbf{95.3} & 87.7 & 86.7 & \textbf{94.6} & 85.5 & 84.4 & \textbf{93.7} & -8.9 & -8.5 & \textbf{-12.2} \\
Houston & 4187 & 4000 & 4672 & +672 & 90.5 & 90.7 & \textbf{96.8} & 87.9 & 87.9 & \textbf{95.9} & 83.4 & 83.0 & \textbf{94.4} & -9.5 & -9.7 & \textbf{-14.2} \\
Philadelphia & 4232 & 4000 & 6431 & +2431 & 91.1 & 91.6 & \textbf{96.6} & 88.9 & 89.2 & \textbf{95.6} & 85.9 & 84.9 & \textbf{94.4} & -10.0 & -10.4 & \textbf{-14.2} \\
Fort Worth & 3917 & 4000 & 4100 & +100 & 91.1 & 92.6 & \textbf{95.1} & 89.3 & 90.9 & \textbf{94.2} & 86.7 & 88.3 & \textbf{92.8} & -9.6 & -10.6 & \textbf{-12.4} \\
Los Angeles & 4057 & 4000 & 3828 & -172 & 89.7 & 92.6 & \textbf{96.5} & 88.1 & 91.2 & \textbf{95.7} & 85.6 & 88.9 & \textbf{94.8} & -9.0 & -10.6 & \textbf{-13.6} \\
Phoenix & 3822 & 4000 & 2467 & -1533 & 93.6 & 93.8 & \textbf{97.5} & 92.1 & 92.4 & \textbf{97.0} & 90.0 & 90.4 & \textbf{96.3} & -11.6 & -11.7 & \textbf{-15.5} \\
Dallas & 4145 & 4000 & 2738 & -1262 & 94.1 & 93.7 & \textbf{98.0} & 91.5 & 91.3 & \textbf{97.5} & 89.5 & 89.2 & \textbf{96.6} & -11.7 & -11.4 & \textbf{-16.2} \\
San Francisco-I & 4115 & 4000 & 3687 & -313 & 93.4 & 94.1 & \textbf{97.9} & 90.0 & 90.2 & \textbf{97.0} & 84.7 & 84.3 & \textbf{95.5} & -11.6 & -12.3 & \textbf{-16.0} \\
Miami & 2653 & 4000 & 1303 & -2697 & 93.5 & 95.1 & \textbf{97.0} & 92.6 & 94.2 & \textbf{96.6} & 91.7 & 93.2 & \textbf{96.0} & -10.8 & -12.1 & \textbf{-14.3} \\
San Diego & 4024 & 4000 & 3534 & -466 & 94.8 & 95.6 & \textbf{97.7} & 93.5 & 94.2 & \textbf{97.1} & 91.1 & 91.4 & \textbf{96.3} & -12.2 & -13.1 & \textbf{-16.1} \\
Seattle & 4206 & 4000 & 2612 & -1388 & 96.9 & 97.2 & \textbf{98.4} & 94.6 & 94.9 & \textbf{97.7} & 90.1 & 90.7 & \textbf{95.6} & -15.7 & -16.1 & \textbf{-17.9} \\
Chicago & 4139 & 4000 & 3088 & -912 & 97.7 & 97.8 & \textbf{98.4} & 97.1 & 97.2 & \textbf{98.1} & 96.0 & 96.0 & \textbf{97.6} & -16.5 & -16.0 & \textbf{-17.2} \\
Denver & 4022 & 4000 & 2112 & -1888 & 97.0 & \textbf{98.0} & 97.8 & 96.5 & \textbf{97.6} & \textbf{97.6} & 95.7 & 97.0 & \textbf{97.2} & -14.6 & \textbf{-16.5} & -15.4 \\
\bottomrule
\end{tabular}
\vspace{1pt}

\begin{minipage}{0.94\textwidth}
\footnotesize
\raggedright
\emph{Note:} Random, Spatial uniform, and Rep. denote random, spatial-uniform, and representative sampling, respectively. $n_s$ is the number of training samples allocated to each scenario, and $\Delta n_s$ reports $n_s^{\mathrm{Rep}}-4000$, i.e., the deviation from equal per-scenario allocation under $K=64{,}000$. $R_\tau$ is the fraction of evaluated locations whose NMSE in dB satisfies $\mathrm{NMSE}_{\mathrm{dB}}\le\tau$. Boldface marks the best displayed value after one-decimal rounding within each scenario and metric.
\end{minipage}
\end{table*}

Fig.~\ref{fig:difficult_allocation_unreliable_area} reports the scenario-level budget allocation and scenario-wise reliability under the fixed global budget. If the $K=64{,}000$ samples were divided uniformly across the 16 scenarios, each scenario would receive $4000$ samples. The representative set clearly departs from this equal split: Columbus, Philadelphia, Indianapolis, Oklahoma, and Houston receive the largest positive $\Delta n_s$, whereas several better covered scenarios receive fewer samples than the equal-allocation baseline. The reliability panel shows the corresponding scenario-wise outcome. The scenarios with large positive allocation are also among the cases where the best baseline leaves a relatively large $-10$ dB unreliable area, and representative sampling reduces this threshold-exceeding area in nearly all scenarios. Therefore, the figure shows an empirical pattern in the experimental results: under a fixed global budget, representative sampling reallocates samples unevenly across scenarios and is accompanied by lower scenario-level unreliable-area ratios.

Table~\ref{tab:scenario_nmse_reliability_summary} provides the corresponding per-scenario evidence for the Transformer-based CSI reconstruction model under the fixed global budget $K=64{,}000$. The proposed representative sampling achieves the highest reliable-area ratios and the lowest mean NMSE in almost every scenario. In difficult scenarios such as Columbus, Philadelphia, Indianapolis, Oklahoma, and Houston, the proposed method assigns more samples than equal per-scenario allocation and substantially increases the reliable-area ratios. For example, Columbus receives $8966$ samples instead of the uniform-allocation value of $4000$, and its $-20$ dB reliable-area ratio increases from $61.5\%$ and $61.3\%$ under random and spatial-uniform sampling to $88.4\%$ under representative sampling.

These results are consistent with the lower-tail coverage objective in \eqref{eq:tail_facility_location}. Because the objective prioritizes locations with the weakest current similarity coverage, scenarios containing more poorly represented propagation conditions can receive a larger fraction of the global sampling budget. The effect is therefore not limited to reducing the average error after training. Rather, the improved similarity coverage is associated with a contraction of the high-error tail and higher reliable-area ratios across scenarios. This scenario-level reliability improvement supports the conclusion that the proposed sampling strategy improves multi-scenario generalization in a more balanced and reliable manner than random or spatial-uniform sampling.

The above comparison further demonstrates that the proposed representative sampling improves both the accuracy and reliability of multi-scenario generalization, providing an effective sampling mechanism for multi-scenario wireless AI deployment under limited training-data budgets.

\section{Conclusion}
In this paper, we proposed a physics-inspired measurement-free proactive representative sampling framework for wireless AI generalization across multiple scenarios. By leveraging publicly available coarse environmental maps together with electromagnetic propagation principles, the proposed method proactively estimates location-wise multipath propagation features and derives a physically interpretable multipath feature similarity metric, without requiring any pre-collected channel measurements. On this basis, representative sampling was formulated as a cardinality-constrained tail-aware similarity-coverage problem, and a stochastic greedy selection heuristic was used to prioritize poorly represented locations under a limited acquisition budget.

Experimental results on multi-city channel-mapping tasks demonstrated that the proposed framework improves sampling efficiency and significantly reduces the amount of training data required for reliable multi-scenario generalization. This work provides a proactive and physically grounded route toward wireless AI data down-scaling, and highlights the potential of combining coarse environmental knowledge with propagation modeling to support data-efficient learning in future wireless systems. We hope that our work can provide help and inspiration for the development of wireless AI.

\bibliographystyle{IEEEtran}
\bibliography{ref}

\end{document}